\documentclass[preprint,11pt]{elsarticle}

\usepackage{graphicx}
\usepackage{xcolor}
\usepackage{amsmath,amssymb}
\usepackage{booktabs}
\usepackage{hyperref}
\AtBeginDocument{\hypersetup{hidelinks}}

\journal{Physics of the Dark Universe}

\newcommand{\dd}{\mathrm{d}}
\newcommand{\eps}{\varepsilon_H}
\newcommand{\Neff}{\mathcal{N}}
\newcommand{\drho}{\delta\rho}
\newcommand{\dth}{\delta\theta}
\newcommand{\Rc}{\mathcal R}
\newcommand{\Beta}{\mathrm{B}}

\begin{document}

\begin{frontmatter}

\title{Cosmological perturbations in interacting group field theory condensate cosmology: the geometric epoch, the bounce and cyclic repetition}

\author[iitk]{Rikpratik Sengupta}
\address[iitk]{Department of Physics, Indian Institute of Technology Kanpur, Kalyanpur 208016, India}

\begin{abstract}
Group field theory (GFT) condensate cosmology with two interactions can yield a bounce, inflaton-free acceleration and recollapse. We construct its linear scalar perturbation theory in a relational frame of massless clock and reference fields, with an effectively reconstructed metric. The radial (volume) and Goldstone (clock-momentum) modes have a quadratic action fixed up to one gradient coefficient, constant in single-sector GFT. On the accelerating plateau they are solved exactly by Hankel functions. For a coefficient scaling as $\rho^{p}$, the curvature perturbations on uniform clock and clock-density slices have spectral indices $n_s-1=-(4+3p)/(3-p)$ and $7(2-p)/(3-p)$, giving $(-4/3,14/3)$ for constant coefficient and $(-36,-14)$ for the relational general relativity scaling $a^4/\pi_\phi^2$, independently of where the vacuum is imposed. Long wavelengths follow separate-universe dynamics and are regular at the bounce; generation during contraction requires growth faster than $\rho^3$; cyclic turnarounds amplify the volume perturbation. With constant coefficient, this perturbation has excessive large-angle CMB power and, under a standard later history, too little on (dwarf) galaxy halo scales. For interaction power $n$ and $p\geq0$, its red tilt is at least $4/(n-2)$ in magnitude. Thus, in this early single-mode, scalar regime, the minimal model cannot source the primordial spectrum. This does not constrain late-time GFT dark-sector phenomenology.
\end{abstract}


\end{frontmatter}

\section{Introduction}

The classical big bang singularity marks the breakdown of general relativity, and a long-standing expectation is that a quantum theory of gravity replaces it by a regular transition from a contracting to an expanding phase. Effective dynamics derived from loop quantum cosmology, spin foams and group field theory (GFT) all contain such a bounce. The next question is whether the bounce and the epochs around it can account for the observed primordial perturbations, which are adiabatic, nearly Gaussian and close to scale invariant, with a scalar tilt $n_s\simeq0.965$ and a tensor-to-scalar ratio below $0.04$ \cite{Planck,BK}. Inflation answers with a scalar field and a tuned potential. Bouncing cosmologies answer either with a contracting phase that generates the spectrum before the bounce, as in matter bounce and ekpyrotic scenarios \cite{Lehners}, or with an accelerating epoch after the bounce. Whether a given quantum gravity bounce can do either is a property of the perturbation theory of that particular model, and it can only be decided by constructing and solving that theory. A definite answer is valuable whichever way it falls, because it turns a qualitative statement about quantum geometry, that it can drive an inflationary epoch, into a statement that observation can test.

GFT is a second-quantised formulation of loop quantum gravity and spin foam models in which the quanta are simplices decorated with group-theoretic data, and spacetime is expected to emerge from the collective behaviour of a large number of them \cite{GOS,GL,GOSjhep}. A homogeneous universe is described by a condensate of quanta whose dynamics follows from the mean-field equation of the condensate. A free massless scalar field is added as a relational clock, and the macroscopic volume is the volume eigenvalue of a single quantum multiplied by the squared modulus $\rho^2$ of the condensate. The effective Friedmann equations of the free theory contain a bounce and a short phase of accelerated expansion \cite{OSW,dCS}. Interactions between the quanta modify the condensate equation by terms that depend on powers of $\rho$. They turn the radial dynamics into the motion of a particle in a potential with a symmetry-breaking structure and make the universe recollapse, so that the solutions are cyclic. For one pair of interaction powers they also produce, after the bounce, an accelerated epoch that can last an arbitrary number of e-folds without an inflaton \cite{dCPS}. This was proposed as geometric inflation. The duration of the epoch requires a tuned hierarchy between the two interaction couplings, and the authors of Ref.~\cite{dCPS} pointed out that the viability of the scenario depends on cosmological perturbations, which they did not compute.

The accelerated epoch is far from slow roll. Its effective equation of state is $w=-1/2$, the Hubble slow-roll parameter is exactly $3/4$, and the effective gravitational coupling that multiplies the clock energy density grows by more than a hundred orders of magnitude over $60$ e-folds. A conventional single-field estimate with a fixed gravitational coupling and a canonical field would give $n_s-1=-6$, but it does not apply here because the fluctuating degrees of freedom are those of the condensate. Their fluctuations change the volume and the clock momentum, and their dynamics has to be derived. The bounce can serve the perturbations in two different ways. Perturbations can be produced on the accelerating plateau after the bounce, in which case the bounce matters only through the state of the modes that are still inside the sound horizon when the plateau begins. They can also be produced in the contraction that precedes the bounce and must then cross it outside the horizon, so that their transfer through the bounce is a dynamical problem. A cyclic universe adds a third question, namely whether the perturbations of one cycle can be followed into the next.

The literature on inhomogeneities of GFT condensates concerns mostly the free or weakly interacting theory, and the present work is related to it in several ways. Gielen and Oriti introduced four reference scalar fields, a clock and three rods, into the GFT and showed that the symmetries of shifts, reversal and rotations of the reference fields force the derivative expansion of the kinetic kernel into the form used in Sec.~2. They also computed the quantum fluctuations of the local volume in a homogeneous coherent state, which have a flat spectrum in rod space and an amplitude that scales as the inverse particle number, with interactions neglected \cite{GO18}. Their mean-field equation, with a gradient coupling that we call $C$, is the starting point for the gradient terms used below, and the flat fluctuation spectrum they find is the white-noise alternative to the initial state assumed here, whose effect is evaluated in Sec.~5. Gerhardt, Oriti and Wilson-Ewing developed the separate universe framework, in which long wavelength inhomogeneities are patches evolving as homogeneous condensates with their own integration constants. Their patch equations reproduce the general relativistic ones in the classical limit and depend on the local GFT energy, interactions are neglected, and going beyond the long wavelength limit requires derivative terms with respect to the rods \cite{GerOW}. The long wavelength limit obtained below is the linearisation of this patch dynamics with interactions restored, and the gradient terms are the derivative terms that they call for. Marchetti and Oriti derived the effective relational dynamics of the volume and its quantum fluctuations for the free homogeneous sector \cite{MO,MOfl}, and Gielen identified the observables that carry perturbations in condensates \cite{Gielen}. Gielen related the quantum fluctuations of a free condensate to the standard formalism of cosmological perturbations \cite{Gielen19}, and Marchetti and Oriti derived relational perturbation equations from coherent peaked states that agree with general relativity at long wavelength and differ from it elsewhere \cite{MO22}. Gielen and Mickel showed that in the simplest GFT bounce the curvature perturbation on uniform-density slices is conserved across the bounce while the comoving one is not \cite{GM23}, which is why both are computed here. Jercher, Marchetti and Pithis obtained perturbation equations from a two-sector Lorentzian Barrett-Crane model, whose long wavelength limit and sub-Planckian modes agree with general relativity \cite{JMP,JMPl}. Gielen and Mickel proposed to reconstruct an effective metric from the GFT energy-momentum tensor \cite{GM24} and derived the scalar perturbation equations of the single-sector free theory, which differ from those of general relativity by the missing factor $a^4/\pi_\phi^2$ in the wave operator and, for some modes, by Euclidean signature \cite{GM25}. They note that interactions might bring the dynamics closer to general relativity. Interactions have been studied mainly at the level of the homogeneous background. De Sousa, Barrau and Martineau examined the geometric inflationary solution and concluded that recontraction follows soon after the accelerated phase \cite{DBM}. Interactions have also been shown to generate dynamical dark energy \cite{OP,MLO,GrO} and, more recently, a dust like component that is a candidate for dark matter \cite{CGOP}. To our knowledge, none of these works solves the mode dynamics of the interacting condensate through the accelerated epoch. That is the subject of this paper.

The physical question can be put simply. In inflation the observed perturbations are the quantum fluctuations of a field that lives in spacetime, and their near scale invariance reflects the slow variation of the expansion rate. In the present scenario there is no such field. What fluctuates is the number of quanta of geometry in each cell of the reference frame, together with the momentum of the clock that those cells carry. Whether these fluctuations can play the role of the inflaton fluctuations is decided by how their effective mass and propagation speed evolve while the universe accelerates, and both are fixed by the structure of the GFT action once the interaction powers are chosen. The test is therefore sharp, and it leads to a comparison with observation that involves no adjustable potential.

The question also matters for theories of gravity beyond general relativity more generally. The accelerating background of the condensate can be reproduced by a modified theory of gravity, for instance by limiting curvature mimetic gravity \cite{dCmim}, and many other frameworks obtain acceleration from a running gravitational coupling instead of a new field. Agreement at the level of the expansion history does not fix the fluctuations, which depend on how neighbouring regions interact. The analysis below shows in a case where this can be followed in detail that an acceptable accelerating background can coexist with fluctuations that are far from acceptable.

The main results are the following. The gradient terms of the quadratic action are derived from the kernel of Ref.~\cite{GO18} and are fixed up to one coefficient, which is constant for single-sector GFT. Two gauge-invariant curvature perturbations are defined and computed, one carried by the radial mode and one by the Goldstone mode. The long wavelength sector reproduces the family of homogeneous solutions, is regular at the bounce and, in the free regime with vanishing GFT energy, reproduces the separate universe mode of general relativity exactly. On the plateau both fluctuation equations are solved in closed form because the plateau has a scaling symmetry, which gives exact spectral indices as functions of the gradient exponent, $-(4+3p)/(3-p)$ and $7(2-p)/(3-p)$. These spectra do not depend on where the vacuum is imposed. A mode can leave the sound horizon in the contraction only if the gradient coefficient grows faster than $\rho^3$. In a cyclic universe the turnaround amplifies the volume perturbation by a closed-form factor. Within the scalar framework and for the gradient choices considered, the minimal interacting GFT bounce is excluded as the origin of the observed spectrum. The exclusion is confronted with data on large angular scales, on galaxy scales and through the non-Gaussianity of the adiabatic mode.

The paper is organised as follows. Section~\ref{sec:model} states the model, its physical setting, the effective relational reconstruction of the metric, the perturbation variables and the status of each ingredient. Section~\ref{sec:bg} derives the homogeneous dynamics. Section~\ref{sec:quad} derives the quadratic theory and its long wavelength sector. Section~\ref{sec:plateau} solves the plateau and obtains the spectra, including their dependence on the initial state. Section~\ref{sec:obs} confronts them with observation. Section~\ref{sec:cyc} treats the contraction and the cyclic repetition. Section~\ref{sec:disc} discusses an effective tensor sector, the dependence of the conclusions on the inputs, their domain of validity and the outlook. \ref{app:multi} considers additional condensate sectors.

\section{The interacting condensate in a relational frame}
\label{sec:model}

A GFT is a quantum field theory of building blocks of space, which are not placed in a spacetime but define it. In GFT condensate cosmology one considers a state in which a large number of these quanta occupy the same configuration, and the macroscopic geometry is read from expectation values of geometric operators in that state. The matter content is a set of massless scalar fields used as clocks and rods, a single clock $\phi$ and three rods $\chi^a$ that serve as spatial coordinates once inhomogeneities are included. The construction is relational, so that a quantity is specified by the values of the scalar fields at which it is evaluated and does not depend on coordinates. In what follows, the free case denotes a condensate without interaction terms, the radial sector denotes the dynamics of the modulus $\rho$ of the condensate, which carries the volume, as opposed to its phase $\theta$, and the emergent geometry denotes the spatially flat FLRW geometry reconstructed from the volume and the clock momentum, with scale factor $a\propto V^{1/3}$.

\subsection{Matter content, epoch and the nature of the condensate}
\label{sec:setting}

The word matter has a restricted meaning in this model. The only matter degrees of freedom are the four massless scalar fields $\phi$ and $\chi^a$. The clock $\phi$ carries the whole of the homogeneous matter energy, the rods serve as a reference frame whose energy is neglected, and there are no baryons, no radiation, no dark matter and no dark energy. The acceleration and the recollapse discussed below are effects of the collective dynamics of the quanta of geometry. When they are described through an effective equation of state, as in Sec.~\ref{sec:bg}, no new substance is implied.

The condensate is not a fluid filling a pre-existing space. It is a state of the GFT in which a very large number of quanta of geometry share one wave function, and the emergent spatial geometry is read from that state. In this respect it differs entirely from models of dark matter haloes made of a Bose-Einstein condensate, in which massive particles condense inside a given spacetime and obey the Gross-Pitaevskii equation there \cite{BH}. The formation of the GFT condensate is expected to be a phase transition of the underlying field theory, and mean-field analyses of tensorial group field theories support the existence of such a transition \cite{MOPT}. The hydrodynamic equation used here does not describe the transition. The condensate is assumed to exist over the whole interval of relational time that is considered, including the contraction that precedes the bounce, so that no instant of formation appears in the solutions.

The epoch addressed is the very early universe. It begins at the bounce, where $\rho$ is of order one, contains the accelerating plateau $1\ll\rho\ll\rho_{\rm end}$ and ends with the recollapse at $\rho_t=4\rho_{\rm end}$. The scenario is meant as an alternative to inflation. Because the minimal model has no radiation or matter era and recontracts shortly after the acceleration, it contains no epoch that could be identified with the present universe, and it therefore makes no statement about a surviving condensate today or about present-day signatures of it. Its only possible contact with observation is through the primordial perturbations that it would hand over to a later hot phase. That handover is not part of the model, and testing the spectra against data presupposes that some completion achieves it without changing their dependence on wavenumber on the scales concerned.

Three further questions about the condensate can be answered within the model, and they should be distinguished from those that cannot. The first concerns its origin. The quanta are the fundamental degrees of freedom of the field theory, the potential $W$ has a minimum away from $\sigma=0$ for the signs chosen, and a condensed phase is one in which the field takes a nonzero expectation value. Since spatial volume and relational time are read from the condensed state, the question of when the condensate formed has no answer in terms of the relational time $\phi$: there is no clock before there is a condensate. The second concerns its persistence. For $Q\neq0$ the term $Q^2/(2\rho^2)$ in the radial energy forbids $\rho$ from reaching zero, so that in the mean field the condensate never disappears, either at the bounce or in any later cycle. This statement is limited by the growth of fluctuations obtained in Sec.~\ref{sec:cyc}, which eventually invalidates an expansion about a homogeneous mean field. The third concerns analogy. The mean field equation of GFT has the form of a Gross-Pitaevskii equation, but it is defined on the space of group elements and clock values, not on physical space, so that the solitonic cores and density profiles of condensate dark matter have no counterpart in it.

The sequence of stages described by the solutions is summarised in Table~\ref{tab:epochs}. In this paper a single field means a single complex condensate mode $\sigma$, that is, the two real variables $\rho$ and $\theta$.

\begin{table}[htbp]
\caption{Stages of the expanding branch of the minimal model. The contracting branch is its time reverse.}
\label{tab:epochs}
\centering
\small
\begin{tabular}{p{0.19\textwidth}p{0.25\textwidth}p{0.25\textwidth}p{0.17\textwidth}}
\toprule
Stage & Range of $\rho$ & Effective behaviour & Duration in e-folds\\
\midrule
Bounce & minimum, $\rho$ of order one & regular, set by $E$ and $Q$ & \\
Approach to plateau & up to $\rho\gg1$ & quantum corrections fade & \\
Acceleration & $1\ll\rho\ll\rho_{\rm end}$ & $\eps=3/4$, $w=-1/2$ & set by $\mu/|\lambda|$\\
Deceleration & $\rho_{\rm end}$ to $4\rho_{\rm end}$ & sextic term takes over & $0.92$\\
Turnaround & $\rho_t=4\rho_{\rm end}$ & recontraction begins & \\
\bottomrule
\end{tabular}
\end{table}

The fluctuation theory below contains one condensate mode, and hence two real fields. It contains no independent perturbation of a dark matter or a dark energy component. The reason is one of temporal ordering. In the GFT literature the dark sector arises either from interaction terms or from further condensate modes that control the expansion at large volume and late relational time \cite{OP,MLO,GrO,CGOP}. On the plateau studied here a single interaction term of a single mode dominates, further interaction terms of lower order are suppressed by powers of $1/\rho$, and further modes with weaker or later acting interactions carry a vanishing fraction of the volume, as shown in \ref{app:multi}. The spectral results of this paper therefore refer to the early single mode stage without dark sector perturbations.

\subsection{Action, mean field and reference frame}

The GFT field $\varphi(g_I,\phi^J)$ depends on group variables $g_I$ and on the values $\phi^J=(\phi,\chi^a)$ of the four reference fields. Its action has the form $S=-\int\bar\varphi\,\mathcal K\varphi+\mathcal V[\varphi,\bar\varphi]$ with a local kernel $\mathcal K$ containing derivatives with respect to the group variables and the reference fields. If the dynamics is invariant under constant shifts of the $\phi^J$, under their reversal $\phi^J\to-\phi^J$ and under rotations of the rods, the derivative expansion of the kernel to second order is forced to be
\begin{equation}
\mathcal K=\mathcal K^0+\mathcal K^1\Delta_\chi+\tilde{\mathcal K}^1\partial_\phi^2+\dots,\qquad\Delta_\chi=\sum_{a=1}^3\partial_{\chi^a}^2,
\label{eq:kernel}
\end{equation}
where the dots denote higher derivatives \cite{GO18}. A condensate is the coherent state $|\sigma\rangle\propto\exp(\int\sigma\hat\varphi^\dagger)|\emptyset\rangle$ with mean field $\sigma=\langle\hat\varphi\rangle$, and the expectation value of the field equation in this state is the Gross-Pitaevskii equation $(\mathcal K^0+\mathcal K^1\Delta_\chi+\tilde{\mathcal K}^1\partial_\phi^2)\sigma-\delta\mathcal V/\delta\bar\sigma=0$. For a state of isotropic quanta with a single dominant spin $j$ the kernel reduces to $j$-dependent couplings $B$, $A$ and $C$, and the free equation reads $(-B+A\partial_\phi^2+C\Delta_\chi)\sigma_j=0$ \cite{GO18}. The interaction terms of Ref.~\cite{dCPS} are functions of $|\sigma|$ without derivatives with respect to the reference fields. With the sign conventions of that reference the mean-field equation is therefore
\begin{equation}
-A\sigma''-C\Delta_\chi\sigma+B\sigma+w|\sigma|^{n-2}\sigma+w'|\sigma|^{n'-2}\sigma=0,
\label{eq:mf}
\end{equation}
with primes denoting derivatives with respect to $\phi$ and $n<n'$. It is the Euler-Lagrange equation of
\begin{equation}
S=\int\dd\phi\,\dd^3\chi\,\Big[A|\sigma'|^2+C|\nabla_\chi\sigma|^2+\mathcal V(\sigma)\Big],
\label{eq:Sc}
\end{equation}
with $\mathcal V=B|\sigma|^2+\tfrac{2w}{n}|\sigma|^n+\tfrac{2w'}{n'}|\sigma|^{n'}$, because $\delta\!\int A|\sigma'|^2/\delta\bar\sigma=-A\sigma''$ and $\delta\!\int C|\nabla\sigma|^2/\delta\bar\sigma=-C\Delta\sigma$ after integration by parts.

In polar variables $\sigma=\rho e^{i\theta}$ one has $\sigma'=(\rho'+i\rho\theta')e^{i\theta}$ and $\nabla\sigma=(\nabla\rho+i\rho\nabla\theta)e^{i\theta}$, so that $|\sigma'|^2=\rho'^2+\rho^2\theta'^2$ and $|\nabla\sigma|^2=(\nabla\rho)^2+\rho^2(\nabla\theta)^2$. The radial and the phase gradient terms therefore carry the same coefficient, which follows from the form $|\nabla\sigma|^2$ and is not an additional assumption. Dividing by $2A$ and defining $c^2=-C/A$ and $W=-\mathcal V/(2A)$, the action becomes
\begin{align}
S=2A\!\int\!\dd\phi\,\dd^3\chi\,\Big[&\tfrac12\rho'^2+\tfrac12\rho^2\theta'^2-W(\rho)\nonumber\\
&-\tfrac12c^2(\nabla\rho)^2-\tfrac12c^2\rho^2(\nabla\theta)^2\Big],
\label{eq:S}
\end{align}
with
\begin{align}
W&=-\frac{m^2}{2}\rho^2+\frac{\lambda}{n}\rho^{n}+\frac{\mu}{n'}\rho^{n'},\nonumber\\
m^2&=\frac BA,\quad\lambda=-\frac wA,\quad\mu=-\frac{w'}A.
\label{eq:W}
\end{align}
The condition $m^2>0$ makes the free solution reproduce at late times the Friedmann equation of general relativity with a massless scalar field \cite{OSW}, and $\mu>0$ excludes expansion faster than exponential at large volume, a big rip \cite{dCPS}. The overall factor $2A$ is negative for these signs. Because it multiplies a Lagrangian of standard form, only its modulus $\mathcal N=2|A|/\hbar$ enters the commutators of the fluctuations. The overall sign interchanges which of the two complex solutions is the annihilation part and leaves the moduli of the mode functions unchanged.

The spatial gradients are relational. The rods $\chi^a$ are coordinates on space, and for isotropic states the spatial metric in these coordinates is $q_{ab}=a^2\delta_{ab}$, with $a^3$ the volume per unit rod cell. A derivative $\partial_{\chi^a}$ measures how the condensate changes when the argument of the group field is moved to the neighbouring value of the rod. A Fourier mode $e^{ik_a\chi^a}$ has a wavenumber $k$ conjugate to the rod, and the physical wavenumber is $k/a$. If the clock and the rods are measured in the same units, then $c^2=-C/A$ is a pure ratio of kernel coefficients and is dimensionless. Both $\sigma$-independent couplings $A$ and $C$ are properties of the kernel and are constants in the single-sector model, so that $c^2$ is then a constant of the action. The single-sector kernel thus implies that the radial and phase gradient coefficients are equal and constant, $c_\rho^2=c_\theta^2=c^2$, and since interactions contain no derivatives of the reference fields they do not modify them. This is the case $p=0$ below. The value of $c^2$, as opposed to its constancy, is not fixed by the homogeneous dynamics, which involves only $A$, $B$, $w$ and $w'$, and it is therefore an effective parameter. Its sign is fixed by stability. The equations of motion are hyperbolic for $c^2>0$, that is $C/A<0$, and since $m^2>0$ means that $A$ and $B$ have the same sign, this is the condition $C/B<0$ that Ref.~\cite{GO18} identifies as the one in which inhomogeneous perturbations decay relative to the homogeneous background. The opposite sign, $C/A>0$, gives elliptic equations with exponential instability at all large wavenumbers \cite{GM25}.

General relativity in relational time requires instead a coefficient $c^2=a^4/\pi_\phi^2\propto\rho^{8/3}$, as follows from the reconstruction below. A constant kernel does not supply it. It would require a state-dependent effective coefficient, which could arise if the dominant spin $j$, on which $A_j$ and $C_j$ depend, changes with the volume, or in a two-sector construction with entanglement between sectors in which the effective coefficient is a free function \cite{JMP}. Neither is part of the present model, and this case is carried as a benchmark. We therefore use the general parametrisation
\begin{equation}
c^2=\kappa^2\rho^{p},\qquad\begin{cases}p=0 & \text{single-sector kernel},\\ p=\tfrac83 & \text{relational GR},\end{cases}
\label{eq:c2}
\end{equation}
where $\kappa^2=-C/A$ for $p=0$ and $\kappa=c_{\rm ph}V_j^{2/3}/(\hbar Q)$ for $p=8/3$, with $c_{\rm ph}=1$ the speed of light of the emergent geometry. All spectral indices below are obtained for general $p$, and $\kappa$ does not enter any of them. For $p\neq0$ the parametrisation is an effective description of possible gradient dynamics and is not derived from the model.

The perturbation analysis uses the language of standard cosmology, a scale factor, a lapse and a perturbed spatial metric, and the status of that language has to be stated. The metric used here is an effective, relationally reconstructed description of the emergent geometry. It is not a fundamental spacetime metric derived at the microscopic level of the GFT, for which the only available proposal is the effective metric of Ref.~\cite{GM24}, and it serves as a device that translates GFT observables into the variables of cosmological perturbation theory. The reconstruction is defined by four identifications. The local volume element in rod coordinates is the expectation value of the second-quantised volume operator in the coherent state, $V(\phi,\chi)=\langle\hat V(\phi^J)\rangle=V_j|\sigma(\phi,\chi)|^2=V_j\rho^2$ for a single dominant spin \cite{GO18}, and the background scale factor is defined by $a^3=V$ per unit rod cell. This is the volume identification of Refs.~\cite{OSW,dCPS}, in which the interacting background was derived. The local clock momentum density is the expectation value of the momentum operator $\hat\pi_\phi=-\tfrac i2\int(\hat\varphi^\dagger\partial_\phi\hat\varphi-\partial_\phi\hat\varphi^\dagger\hat\varphi)$ \cite{GO18}, which gives $\pi_\phi=\hbar\,\mathrm{Im}(\bar\sigma\sigma')=\hbar\rho^2\theta'=\hbar Q$. The lapse follows from the classical definition of the momentum conjugate to a massless clock, $\pi_\phi=V\dot\phi/N$ \cite{GO18}. When the clock is also the time coordinate, $\dot\phi=1$ and $N=V/\pi_\phi$, so that the proper time per unit of relational time is $\dd t=(V/\pi_\phi)\dd\phi$. This is the relation $N=a^3/\pi_0$ of the harmonic relational gauge of Ref.~\cite{GM25}, with $\pi_\phi$ in place of $\pi_0$. Finally, for scalar perturbations the spatial metric in rod coordinates is parametrised as $h_{ij}=a^2[(1+2\Rc)\delta_{ij}+2\partial_i\partial_jE]$ and the lapse as $N=\bar N(1+\alpha)$, with the notation of Ref.~\cite{GM25} in which $\Rc=-\psi$. This parametrisation is imported from standard perturbation theory. The GFT observables determine two combinations, $\delta\ln V=3\Rc+\nabla^2E$ and, through the lapse relation, $\alpha=\delta\ln V-\delta\ln\pi_\phi$, but they do not determine $\Rc$ and $E$ separately. The curvature perturbation is therefore identified only up to the term $\tfrac13\nabla^2E$, which vanishes at long wavelength.

The alternative reconstruction of Ref.~\cite{GM24} reads the clock momentum and the scale factor from the Noether tensor of the GFT action under shifts of the reference fields, $\pi_0=\mathrm{sgn}(\mathcal K^{(2)})\langle\mathcal T^{00}\rangle$ and $a^4=-\pi_0\langle\mathcal T^{aa}\rangle$ for a homogeneous state. For the mean-field condensate, $\langle\mathcal T^{00}\rangle$ is the conserved GFT energy density $E$ and $\langle\mathcal T^{aa}\rangle$ is, up to sign, the Lagrangian density $\tfrac12\rho'^2+\tfrac12\rho^2\theta'^2-W$. On the plateau the kinetic and potential parts of this Lagrangian add to $\tfrac25|\lambda|\rho^5$ while $E$ is of order one, so that the scale factor of that construction scales, up to constants and signs, as $a^4\propto E\rho^5$, whereas the volume identification gives $a^4=V^{4/3}\propto\rho^{8/3}$. The two identifications describe different effective cosmologies for the interacting condensate. The geometric inflationary epoch of Ref.~\cite{dCPS} is formulated in the second, and the first has been developed only for the free theory. Since the aim is to test the scenario as it was formulated, the effective metric of Ref.~\cite{GM24} is not used for the interacting background, and its extension to interactions is a separate problem.

With this reconstruction the volume perturbation is related to the curvature perturbation by
\begin{equation}
\Rc+\tfrac13\nabla^2E=\tfrac23\,\frac{\delta\rho}{\rho}.
\label{eq:zeta}
\end{equation}
Under a spatial diffeomorphism $x^i\to x^i+\partial^i\xi$ the variable $\Rc$ is invariant and $E$ shifts by $\xi$, so the right-hand side equals the curvature perturbation of the gauge of Maldacena \cite{Maldacena}, in which $E=0$ and $\Rc$ is the variable of standard theory \cite{MFB}, up to one third of the divergence of the displacement between the frame and that gauge. As emphasised in Ref.~\cite{GM24}, volume perturbations alone are not gauge invariant. Here the reference frame fixes the gauge completely, and Eq.~\eqref{eq:zeta} states how the frame-gauge volume perturbation is related to the gauge-invariant variable. The term with two spatial derivatives vanishes for modes far outside the sound horizon, where the spectra are evaluated. The variable $\Rc$ is the curvature perturbation on uniform-clock slices, which equals the comoving curvature perturbation of general relativity because the clock is the only matter field. The lapse and the clock momentum are related through $\delta\ln\pi_\phi=\delta\ln V-\alpha$, and writing $\delta Q$ for the perturbation of $Q=\pi_\phi/\hbar$ one finds
\begin{equation}
\alpha=3\Rc-\frac{\delta Q}{Q}\quad\text{(at long wavelength).}
\label{eq:lapse}
\end{equation}
The energy density of the clock is $\rho_m=\pi_\phi^2/(2V^2)$, the classical density of a stiff fluid. On slices of uniform $\rho_m$ one has $V\propto\pi_\phi$, so the curvature perturbation on these slices is
\begin{equation}
\zeta_\rho=\tfrac13\,\delta\ln V\big|_{\rho_m}=\frac{\delta Q}{3Q}.
\label{eq:zetarho}
\end{equation}
In general relativity with a single clock the variables $\Rc$ and $\zeta_\rho$ coincide on large scales. In the condensate they can differ, because the local clock origin and the local clock momentum are independent integration constants, as shown in Sec.~4. The variable $\zeta_\rho$ is the one called $\zeta$ in Ref.~\cite{GM25}, and the difference between the two variables in the GFT bounce is the observation of Ref.~\cite{GM23}.

The fluctuations are quantised canonically with $\phi$ as time and the rods as space, as in the Hamiltonian formulation of GFT with several scalar fields \cite{GP,GM25}. For a mode with action $\mathcal N\int L\,\dd\phi$ the canonical momentum is $\mathcal N\partial L/\partial q'$ and the commutator is $[q,\mathcal N\partial L/\partial q']=i$ in units $\hbar=1$. For a mode whose frequency $\omega$ is much larger than the rate of change of the background, the positive-frequency solution is $q=e^{-i\int\omega\dd\phi}/\sqrt{2\mathcal N\omega}$, and a mode in this adiabatic vacuum has $\langle|q_k|^2\rangle=1/(2\mathcal N\omega)$. The dimensionless spectrum of a variable $X$ is $\mathcal P_X=k^3\langle|X_k|^2\rangle/(2\pi^2)$. Since $\mathcal N$ multiplies all spectra, spectral indices do not depend on it, and amplitudes are not predicted. The Gaussian vacuum of this quadratic theory for modes inside the sound horizon is an assumption. It is the natural state for a coherent condensate whose quanta have fluctuations in their ground state, and it differs from the flat spectrum that Ref.~\cite{GO18} finds for the local volume in a homogeneous coherent state, whose effect is evaluated in Sec.~5.

The analysis rests on five premises. The first is the effective GFT action with reference fields of Eq.~\eqref{eq:kernel}, truncated at second derivatives, in the mean-field approximation with a single dominant spin and derivative-free interactions. The second is the volume and clock-momentum identification, the third is the effective relational reconstruction of lapse and scalar metric perturbations, the fourth is the canonically quantised quadratic fluctuation theory with the adiabatic vacuum for modes inside the sound horizon, and the fifth is the gradient coefficient of Eq.~\eqref{eq:c2}. Table~\ref{tab:status} classifies the principal ingredients as derived from the interacting GFT background, derived once the quadratic action is adopted, imported from general relativity or from relational effective descriptions, or left as an assumption or open microscopic input.

\begin{table}[htbp]
\caption{Status of the principal ingredients. Class (i): derived from the interacting GFT background. Class (ii): derived once the quadratic action of Eq.~\eqref{eq:S} is adopted. Class (iii): imported from general relativity or from relational effective descriptions. Class (iv): assumption or open microscopic input.}
\label{tab:status}
\footnotesize
\begin{tabular}{p{0.48\textwidth}cp{0.33\textwidth}}
\toprule
Ingredient & Class & Origin\\
\midrule
Radial equation, charge conservation, GFT energy, effective potential; plateau with $\eps=3/4$, $0.92$ e-fold recollapse, growth of $G_{\rm eff}$, free-case bound & (i) & Effective action of Ref.~\cite{dCPS}; Sec.~\ref{sec:bg}\\
Form of the quadratic action, equality of radial and phase gradient coefficients, constancy of $c^2$ for $p=0$ & (ii) & Kernel of Eq.~\eqref{eq:kernel} with derivative-free interactions\\
Mode equations, long wavelength family, regular bounce, Hankel solutions, spectral indices, contraction criterion, cyclic amplification & (ii) & Secs.~\ref{sec:quad} to \ref{sec:cyc}\\
Sign of $c^2$ & (iii) & Stability analysis of Refs.~\cite{GO18,GM25}\\
Scaling $c^2\propto a^4/\pi_\phi^2$ for $p=8/3$ & (iii)/(iv) & Relational harmonic gauge; not derived in the single-sector interacting model\\
Volume $V=V_j\rho^2$, clock momentum $\pi_\phi=\hbar Q$, lapse $N=V/\pi_\phi$, scalar metric parametrisation & (iii) & Refs.~\cite{GO18,OSW,GM25}\\
Value of $c^2$, isotropy, flatness, single dominant spin, Gaussian adiabatic vacuum & (iv) & Assumptions of the model\\
Tensor sector & (iii)/(iv) & Effective-gravity ansatz; Sec.~\ref{sec:disc}\\
Matter content limited to the massless clock and rods & (iv) & Definition of the model; Sec.~\ref{sec:setting}\\
Dark sector degrees of freedom: no independent dark matter or dark energy perturbation and no further condensate mode in the quadratic action & (iv) & Single mode truncation, appropriate to the early epoch; \ref{app:multi}\\
Interaction independent of the phase of $\sigma$, so that $Q$ is conserved & (iv) & Effective action of Ref.~\cite{dCPS}\\
Standard later history used to compare with data & (iii)/(iv) & Not contained in the model; Sec.~\ref{sec:obs}\\
\bottomrule
\end{tabular}
\end{table}

\section{Homogeneous dynamics}
\label{sec:bg}

In the notation of Eq.~\eqref{eq:W} and with the charge $Q=\rho^2\theta'$, the homogeneous condensate obeys
\begin{equation}
\rho''=m^2\rho+\frac{Q^2}{\rho^3}-\lambda\rho^{n-1}-\mu\rho^{n'-1},
\label{eq:rho}
\end{equation}
which follows from the real part of Eq.~\eqref{eq:mf} for $\sigma=\rho e^{i\theta}$ with $\theta'=Q/\rho^2$, while the imaginary part is $(\rho^2\theta')'=0$. This is the motion of a particle in the potential $U=Q^2/(2\rho^2)+W$, with conserved GFT energy $E=\tfrac12\rho'^2+U$. The charge is the clock momentum divided by $\hbar$.

To identify the accelerating epoch define $g=\rho'/\rho$. With $V=V_j\rho^2$ and $\dd t=(V/\pi_\phi)\dd\phi$ the Hubble rate is $H=\tfrac13V_t/V=\tfrac23g\,\dot\phi$ with $\dot\phi=\pi_\phi/V$. Using $\rho'^2=2(E-U)$ one has $H^2=(4/9)g^2\dot\phi^2\propto(E-U)\rho^{-6}$, and since $\dot\phi/H=3/(2g)$ and $H'/H=\tfrac12\rho'\,\partial_\rho\ln[(E-U)\rho^{-6}]$,
\begin{equation}
\eps=-\frac{\dot H}{H^2}=-\frac{\dot\phi}{H}\frac{H'}{H}=\frac34\left[6+\frac{\rho U_\rho}{E-U}\right].
\label{eq:eps}
\end{equation}
The expansion accelerates, $\ddot a/a=H^2(1-\eps)>0$, exactly when $\rho U_\rho+\tfrac{14}{3}(E-U)<0$, in agreement with Ref.~\cite{dCPS}. When a single term $\lambda\rho^n$ with $\lambda<0$ dominates at large $\rho$, one has $E-U\simeq-\lambda\rho^n/n$ and $\rho U_\rho\simeq\lambda\rho^n$, so that $\eps=\tfrac34(6-n)$. Acceleration needs $n>14/3$, and $n=5$ is the only integer with $0<\eps<1$. It gives $\eps=3/4$, a power law $a\propto t^{4/3}$ and an effective equation of state $w=-\tfrac12$, whereas $n=6$ is de Sitter and $n>6$ is phantom. The plateau is the regime $1\ll\rho\ll\rho_{\rm end}$ in which $\lambda\rho^5/5$ dominates the potential.

In the free case $y=\rho^2$ obeys $y'^2=4(m^2y^2+2Ey-Q^2)$, whose solution is $y=[S\cosh\vartheta-E]/m^2$ with $S=\sqrt{E^2+m^2Q^2}$ and $\vartheta=2m(\phi-\Phi)$. Set $\varsigma=m^2Q^2$. The bounce is the smaller root of $m^2y^2+2Ey-Q^2=0$, namely $\rho_b^2=(\sqrt{E^2+\varsigma}-E)/m^2$, and acceleration ends at the root of $4m^2y^2+14Ey-10Q^2=0$, namely $\rho_\star^2=(\sqrt{49E^2+40\varsigma}-7E)/(4m^2)$. Let $\gamma=40/49$ and use the identity $\sqrt{E^2+\ell}-E=\ell/(\sqrt{E^2+\ell}+E)$. For $\varsigma=1$ the ratio $R=\rho_\star^2/\rho_b^2$ is then $R=\tfrac{10}7f_1(E)/f_\gamma(E)$ with $f_\ell(E)=\sqrt{E^2+\ell}+E$. Since $\dd\ln f_\ell/\dd E=1/\sqrt{E^2+\ell}$, one has $\dd\ln R/\dd E=(E^2+1)^{-1/2}-(E^2+\gamma)^{-1/2}<0$ for $\gamma<1$. As $E\to+\infty$ one finds $f_1/f_\gamma\to1$ and $R\to10/7$, while as $E\to-\infty$ one has $f_\ell\to\ell/(2|E|)$, so that $f_1/f_\gamma\to1/\gamma=49/40$ and $R\to7/4$. The number of e-folds is $\tfrac13\ln R$, and therefore $\tfrac13\ln\tfrac{10}7<\Neff<\tfrac13\ln\tfrac74$, that is $0.119<\Neff<0.187$ for all parameters. A numerical scan reproduces both limits to six digits.

For $(n,n')=(5,6)$ and $\rho\gg1$ the acceleration condition on the plateau is $\tfrac1{15}\lambda\rho^5+\tfrac29\mu\rho^6=0$, obtained from $\rho U_\rho+\tfrac{14}{3}(E-U)$ with $U\simeq\lambda\rho^5/5+\mu\rho^6/6$, so that acceleration ends at $\rho_{\rm end}=-3\lambda/(10\mu)$. For a bounce at $\rho=1$ and $N$ e-folds of acceleration, $\rho_{\rm end}=e^{3N/2}$ fixes $\mu=-\tfrac3{10}\lambda e^{-3N/2}$. The turning point of the orbit is the zero of $E-U\simeq-\lambda\rho^5/5-\mu\rho^6/6$, which is $\rho_t=-6\lambda/(5\mu)=4\rho_{\rm end}$. The interval between the end of acceleration and the turning point is $\tfrac23\ln4\simeq0.92$ e-folds for all couplings, and no radiation era can occur in it. The corresponding ratio of scale factors, $4^{2/3}\simeq2.5$, agrees with the background analysis of Ref.~\cite{DBM}. If the effective gravitational coupling is defined by $H^2=\tfrac{4\pi}{3}G_{\rm eff}\dot\phi^2$, then $G_{\rm eff}=g^2/(3\pi)$ with $g^2=2(E-U)/\rho^2\simeq\tfrac25|\lambda|\rho^3$ on the plateau. Consequently $G_{\rm eff}\propto\rho^3\propto a^{9/2}$, and it grows by $e^{9N/2}\sim10^{117}$ for $N=60$. Numerical integration for $\lambda=-3$, $m=Q=1$ and $N=60$ confirms $\eps=0.7500$ to four digits over most of the plateau, acceleration ending at $N=60.0000$ and $\ln\rho_t-\ln\rho_{\rm end}=1.38629$. The plateau is not general relativity with a barotropic fluid. Its effective sound speed squared would be $-1/2$, and the reduction fails because $E$ and $Q$ vary between solutions, so that the pressure is not a function of the density alone once perturbations are present.

The physical origin of the acceleration is the growth of the effective gravitational coupling. The clock energy density falls as $a^{-6}$, as for any stiff fluid, while $G_{\rm eff}$ rises as $a^{9/2}$, and the product decays only as $a^{-3/2}$, which is the behaviour of a fluid with $w=-1/2$. A plateau of this kind is an attractor of the homogeneous equations in the sense that every other term in the potential loses importance as $\rho$ grows, until the term with power $n'$ takes over. An additional quartic interaction, which in other treatments produces a dust like contribution \cite{CGOP}, would be suppressed on the plateau by $1/\rho$ relative to the quintic term and would leave all the exponents derived below unchanged.

For $\rho\gg1$ the terms neglected in $U\simeq\lambda\rho^5/5$ are smaller than the retained one by $m^2\rho^{-3}$, $E\rho^{-5}$, $Q^2\rho^{-7}$ and, for $\mu\rho^6/6$, by $\rho/\rho_{\rm end}$. In the mode equations of Sec.~4 the term $-3\theta_0'^2\drho$ is smaller than $10g^2\drho$ by $\rho^{-7}$, and the coupling $(2Q/\rho_0^3)p_\theta$ in the radial equation is smaller by a factor of order $Q\rho^{-7/2}$ at the exit of a mode, using $|p_\theta|\sim\rho\sqrt{\omega/2}$, $|\drho|\sim(2\omega)^{-1/2}$ and $\omega\sim g\propto\rho^{3/2}$. The spectral indices are exponents of power laws in $k$ at fixed late time, and after exit the evolution of every mode is the $k$-independent growing solution of the $k=0$ equation. Corrections therefore change the amplitude of all modes by the same factor, provided that the exit radius is much larger than one and much smaller than $\rho_{\rm end}$.

\section{Quadratic theory and the long wavelength sector}
\label{sec:quad}

Expanding Eq.~\eqref{eq:S} to second order around a homogeneous solution $(\rho_0,\theta_0)$ with $\theta_0'=Q/\rho_0^2$, and writing $\rho=\rho_0+\drho$ and $\theta=\theta_0+\dth$, the terms quadratic in the fluctuations in $\tfrac12\rho'^2+\tfrac12\rho^2\theta'^2-W$ are $\tfrac12\drho'^2+\tfrac12\rho_0^2\dth'^2+2\rho_0\theta_0'\drho\,\dth'+\tfrac12\theta_0'^2\drho^2-\tfrac12W''\drho^2$, so that
\begin{align}
\mathcal L_2=&\tfrac12\drho'^2+\tfrac12\rho_0^2\dth'^2+2\rho_0\theta_0'\,\drho\,\dth'\nonumber\\
&+\tfrac12(\theta_0'^2-W'')\drho^2-\tfrac12c^2(\nabla\drho)^2\nonumber\\
&-\tfrac12c^2\rho_0^2(\nabla\dth)^2 .
\end{align}
The momenta are $p_\rho=\drho'$ and $p_\theta=\rho_0^2\dth'+2\rho_0\theta_0'\drho$, and the second is the perturbation $\delta Q$ of the charge density, since $\delta(\rho^2\theta')=\rho_0^2\dth'+2\rho_0\theta_0'\drho$. The Hamiltonian density is $\tfrac12p_\rho^2+(p_\theta-2Q\drho/\rho_0)^2/(2\rho_0^2)+\tfrac12(W''-\theta_0'^2)\drho^2+\tfrac12c^2k^2(\drho^2+\rho_0^2\dth^2)$, and for a Fourier mode
\begin{align}
\drho'&=p_\rho,\nonumber\\
p_\rho'&=\frac{2Q}{\rho_0^3}\Big(p_\theta-\frac{2Q\drho}{\rho_0}\Big)-(W''-\theta_0'^2+c^2k^2)\drho,\nonumber\\
\dth'&=\frac{1}{\rho_0^2}\Big(p_\theta-\frac{2Q\drho}{\rho_0}\Big),\nonumber\\
p_\theta'&=-c^2k^2\rho_0^2\dth .
\label{eq:modes}
\end{align}
The two pairs of variables have a direct physical meaning. The radial fluctuation $\delta\rho$ changes the number of quanta of geometry in a cell of the reference frame, and hence its volume. The momentum $p_\theta$ changes the amount of clock momentum held by the cell. The gradient terms let neighbouring cells exchange these quantities, while the mass term records how strongly the self-interaction of the quanta amplifies a local excess.
The last equation is the continuity equation of the U(1) charge, $\delta Q'+\nabla\cdot\mathbf J=0$, with current $\mathbf J=c^2\rho_0^2\nabla\dth$ up to a sign. With the identification of the clock momentum with the charge, it expresses the conservation of the clock-momentum density, the same conservation law that fixes the harmonic gauge in the relational coordinates of general relativity \cite{GM25}.

The kinetic matrix is positive definite, so there are no ghosts in the condensate variables, and the negative effective energy density that supports the bounce does not correspond to a negative kinetic energy. The radial mode has mass squared $W''-\theta_0'^2$, which on the plateau is $-4|\lambda|\rho^3=-10g^2$ and therefore comparable to the rate of change of the background, so it cannot be integrated out. The potential term is negative on the plateau, so growing solutions exist for $c^2k^2<|W''-\theta_0'^2|$. Because $c^2k^2$ enters the frequency matrix additively and positively, the growth rate at any $k$ does not exceed the rate at $k=0$, which is the sensitivity of the background to its integration constants, and no instability beyond that arises.

For $k\to0$ the gradient terms vanish, $p_\theta$ is conserved, and Eqs.~\eqref{eq:modes} are the linearisation of the homogeneous system. Their solutions are the derivatives of the three-parameter family of homogeneous solutions with respect to $E$, $Q$ and the bounce time $\Phi$. Since the dynamics is autonomous, $\partial_\Phi\rho=-\rho'$, and a shift of the bounce time gives $\Rc=-\tfrac23g\,\delta\Phi=-H\delta\phi/\dot\phi$. Integration of Eqs.~\eqref{eq:modes} at $k=0$ from the bounce with $\drho=-\rho'$, $p_\rho=-\rho''$, $\dth=-\theta_0'$ and $p_\theta=0$ reproduces these relations to a relative accuracy of $4\times10^{-14}$, which verifies the derivation of the linear system.

This long wavelength sector is the linearisation of the separate universe framework of Ref.~\cite{GerOW}. In that framework each patch is a homogeneous condensate with its own integration constants, the relational time $\phi$ is common to all patches, which corresponds to uniform-clock slicing, the volume of a patch is $V_n=V_j\rho_n^2$ with clock momentum $(\pi_\phi)_n=\hbar Q_n$, and the lapse of a patch is $N_n=V_n/(\pi_\phi)_n$ in relational time. These are the identifications of Sec.~2. Interactions are neglected in Ref.~\cite{GerOW}, and its equations depend on the local GFT energy $E_n$, which cannot be expressed through cosmological variables. The structural agreement claimed here consists of the same set of local integration constants, the same identifications and the same slicing, extended to the interacting condensate, together with the quantitative agreement with general relativity of the charge mode in the free regime with $E=0$, shown below. The modes generated by $E$ and $\Phi$ do not agree with general relativity. The dependence on the local energy that Ref.~\cite{GerOW} finds is the same feature, and it is the reason why $\Rc$ and $\zeta_\rho$ differ.

Because $\zeta_\rho=p_\theta/(3Q)$, the variable $\zeta_\rho$ is exactly conserved at $k=0$, at all times, and does not depend on $\Phi$. In the free case $\Rc=\tfrac13\partial\ln\rho^2$ is explicit. With $\vartheta=2m(\phi-\Phi)$ one finds
\begin{align}
\Rc_\Phi&=-\frac23\frac{mS\sinh\vartheta}{S\cosh\vartheta-E}\,\delta\Phi,\nonumber\\
\Rc_E&=\frac{E\cosh\vartheta-S}{3S(S\cosh\vartheta-E)}\,\delta E,\nonumber\\
\Rc_Q&=\frac{m^2Q\cosh\vartheta}{3S(S\cosh\vartheta-E)}\,\delta Q .
\label{eq:modesfree}
\end{align}
At the bounce these equal $0$, $-1/(3S)$ and $m^2Q/[3S(S-E)]$, and at late times they tend to the constants $-\tfrac23m\,\delta\Phi$, $E\,\delta E/(3S^2)$ and $m^2Q\,\delta Q/(3S^2)$. All three are finite at the bounce. The singularity of the Mukhanov-Sasaki variable \cite{MFB} at $H=0$ comes from its factor $1/H$, whereas $\drho/\rho$ is built from the condensate and is finite wherever $\rho>0$. On the plateau the adiabatic mode $\Rc_\Phi=-\tfrac23g\,\delta\Phi$ grows with $g\propto\rho^{3/2}$, the perturbative counterpart of the growth of $G_{\rm eff}$.

For $E=0$ the charge mode is $\Rc_Q=\zeta_\rho=\delta Q/(3Q)$ at all $\phi$, including the bounce. This is the separate universe mode of general relativity with a massless scalar field, $\zeta=\delta\pi_\phi/(3\pi_\phi)$, and it satisfies the momentum constraint of general relativity at long wavelength, $\alpha=\dot\Rc/H=3\Rc'/(2g)$, identically, because $\alpha=3\Rc-\delta Q/Q=0$ by Eq.~\eqref{eq:lapse} and $\Rc'=0$. The variation of the bounce time does not satisfy the constraint. With $\delta Q=0$ the violation is $(g'/g-2g)\delta\Phi$, which tends to $-2m\,\delta\Phi$ at late times in the free regime. In general relativity a shift of the clock origin at fixed clock momentum is not an independent mode, because the constraint relates it to $\delta\pi_\phi$. The condensate equations treat $E$, $Q$ and $\Phi$ as independent integration constants, and this is why $\Rc$ and $\zeta_\rho$ differ and both are computed.

The gradient expansion is exact in the amplitude at leading order in $k^2$. Each patch evolves as a homogeneous solution with local constants, so that $\Rc=\tfrac23\ln[\rho(\phi;E+\delta E,Q+\delta Q,\Phi+\delta\Phi)/\bar\rho]$ holds nonlinearly. On the plateau $\rho'=a_\lambda\rho^{5/2}$ with $a_\lambda^2=2|\lambda|/5$ integrates to $\rho=[\tfrac32a_\lambda(\phi_s-\phi)]^{-2/3}$, with blow-up at $\phi_s$. With $u=\phi_s-\phi$ one has $g=2/(3u)$ and, for the adiabatic mode,
\begin{equation}
\Rc=-\tfrac23\ln\!\Big(1+\frac{\delta\Phi}{u}\Big)=-\tfrac23\ln\!\big(1+\tfrac32g\,\delta\Phi\big).
\label{eq:nl}
\end{equation}
In terms of the Gaussian field $\Rc_g=-g\,\delta\Phi$ this is $\Rc=\Rc_g+\tfrac34\Rc_g^2+\dots$, a local nonlinearity parameter $f_{\rm NL}=5/4$. A patch with $\delta\Phi=-u$ reaches the end of the plateau at the present time, so the nonlinear regime appears as a shift of the local end time of the plateau, and linearity requires $|g\,\delta\Phi|\ll1$.

\section{The plateau and the spectra}
\label{sec:plateau}

On the plateau $\theta_0'=Q/\rho^2$ is negligible, the coupling between the sectors is small as shown in Sec.~3, and the two sectors decouple. With $x=\ln\rho$ one has $\rho'=g\rho$ and $g=a_\lambda\rho^{3/2}$, so that $\partial_\phi=g\partial_x$ and $\partial_\phi^2=g^2(\partial_x^2+\tfrac32\partial_x)$ because $g_x/g=3/2$. The radial equation $\drho''=-(W''+c^2k^2)\drho$ with $W''\simeq-4|\lambda|\rho^3=-10g^2$ becomes
\begin{equation}
y_{xx}+\tfrac32\,y_x-10\,y+q^2e^{-(3-p)x}y=0,
\label{eq:plateau}
\end{equation}
where $y=\drho$, $q=\kappa k/a_\lambda$ and $c^2k^2/g^2=q^2e^{-(3-p)x}$. The substitution $y=e^{-3x/4}f$ together with $z=\tfrac{2q}{3-p}e^{-(3-p)x/2}$ gives $f_{xx}-\tfrac{169}{16}f+q^2e^{-(3-p)x}f=0$ and then Bessel's equation $z^2f_{zz}+zf_z+(z^2-\nu^2)f=0$ with
\begin{equation}
\nu=\frac{13}{2(3-p)}.
\end{equation}
The variable $z=\int_x^\infty(c k/g)\,\dd x$ is the oscillation phase that the mode would still accumulate before the blow-up of the plateau. A mode is inside the sound horizon for $z\gg1$ and outside it for $z\ll1$, and horizon exit occurs at $z\sim1$, that is $c k\sim g$.

For $z\gg1$ the frequency is $\omega=ck=g(3-p)z/2$ and the adiabatic vacuum is $(2\omega)^{-1/2}e^{-i\int\omega\dd\phi}$. The asymptotic form $H^{(1)}_\nu(z)\simeq\sqrt{2/(\pi z)}e^{i(z-\nu\pi/2-\pi/4)}$ has the correct time dependence, because $z$ decreases in time by $\dd z=-\omega\dd\phi$, and matching the amplitudes gives
\begin{equation}
y=\sqrt{\frac{\pi}{2a_\lambda(3-p)}}\;e^{-3x/4}\,H^{(1)}_\nu(z).
\label{eq:hankel}
\end{equation}
The amplitude constant is independent of $k$, since $(2\omega)^{-1/2}=(a_\lambda e^{3x/2}(3-p)z)^{-1/2}$ equals $A_0e^{-3x/4}\sqrt{2/(\pi z)}$ for all $x$ and $z$. Numerical integration from the WKB vacuum at $z=1500$ reproduces Eq.~\eqref{eq:hankel} to a relative accuracy between $10^{-7}$ and $4\times10^{-5}$ for five values of $p$. After exit, $H^{(1)}_\nu(z)\to-i(\Gamma(\nu)/\pi)(2/z)^\nu$, so that $y\propto e^{-3x/4}e^{13x/4}=\rho^{5/2}=\rho'$, which is the growing mode of the long wavelength limit, and $\Rc\propto g$. At a fixed late time $z\propto q\propto k$, so that $|\drho_k|\propto k^{-\nu}$, and since $\mathcal P_{\Rc}\propto k^3|\drho_k|^2$,
\begin{equation}
\mathcal P_{\Rc}\propto k^{3-2\nu},\qquad n_s-1=3-\frac{13}{3-p}=-\frac{4+3p}{3-p}.
\label{eq:ns}
\end{equation}
The exact power law is a consequence of the scaling symmetry $\rho\to s\rho$, $\phi\to s^{-3/2}\phi$ of the plateau, under which $k$ rescales as $s^{(3-p)/2}$ and the spectrum can only be a power law. The exponent follows from the radial mass $-10g^2$, which gives the number $169/16=(13/4)^2$ and hence the order $\nu$. The constant coefficient gives $n_s-1=-4/3$ and relational general relativity gives $-36$. Scale invariance requires $p=-4/3$, and the measured $n_s-1=-0.035$ requires $p=-1.283\pm0.006$.

The steepness has a simple physical reading. After leaving the sound horizon a mode is amplified in proportion to the expansion rate in relational time, which grows as $\rho^{3/2}$, because a local excess of quanta strengthens the local coupling and accelerates its own growth. Modes of longer wavelength leave earlier and are amplified for longer, so that power accumulates on large scales and the spectrum is red. The larger the exponent $p$, the faster the sound speed rises with the volume, the more the exit of successive wavenumbers is spread over the history of the plateau, and the larger is the difference in amplification between neighbouring scales. In inflation the growth of this adiabatic mode is absent because the expansion rate is nearly constant.

\begin{figure}[htbp]
\centering
\includegraphics[width=\textwidth]{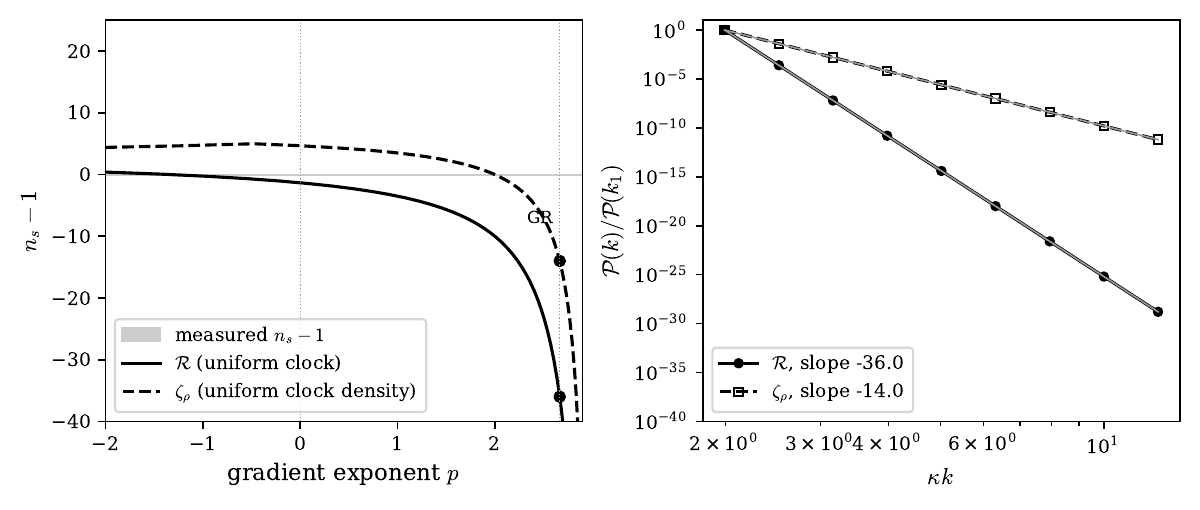}
\caption{Left: exact spectral indices against the exponent $p$ of the gradient coefficient for the curvature perturbation on uniform clock slices (solid) and on uniform clock-density slices (dashed). The band is the observed value, and the points mark relational general relativity, $p=8/3$. Right: spectra at late times on the plateau for $p=8/3$, from numerical integration of the radial and Goldstone mode equations started in the adiabatic vacuum deep inside the sound horizon, with the analytic slopes $-36$ and $-14$ shown as grey lines.}
\label{fig:ns}
\end{figure}

The variable $\zeta_\rho=p_\theta/(3Q)$ is governed by the phase sector. With $\theta_0'\to0$, Eqs.~\eqref{eq:modes} give $\dth'=p_\theta/\rho^2$ and $p_\theta'=-c^2k^2\rho^2\dth$. Differentiating the second equation and substituting the first yields $(p_\theta'/(c^2\rho^2))'=-k^2p_\theta/\rho^2$, that is $p_\theta''-(\ln c^2\rho^2)'p_\theta'+c^2k^2p_\theta=0$ with $(\ln c^2\rho^2)'=(p+2)g$. With $p_\theta'=g\,p_x$ and $p_\theta''=g^2(p_{xx}+\tfrac32p_x)$ this becomes
\begin{align}
p_{xx}+\mathcal A\,p_x+q^2e^{-(3-p)x}p&=0,\nonumber\\
\mathcal A=\tfrac32-(p+2)&=-\big(p+\tfrac12\big).
\label{eq:gold}
\end{align}
The substitution $p_\theta=e^{-\mathcal Ax/2}f$ gives $f_{xx}-(\mathcal A^2/4)f+q^2e^{-(3-p)x}f=0$ and, with the same $z$, Bessel's equation of order $\nu_p=|\mathcal A|/(3-p)=|p+\tfrac12|/(3-p)$. The adiabatic vacuum of the phase mode has $|\dth|=(2\omega\rho^2)^{-1/2}$ and therefore $|p_\theta|=\rho^2\omega|\dth|=\rho\sqrt{\omega/2}$ with $\omega=g(3-p)z/2$. At a matching point $x_i$ with fixed $z_i$ the vacuum amplitude $e^{x_i}\sqrt{a_\lambda e^{3x_i/2}(3-p)z_i/4}$ must equal $e^{-\mathcal Ax_i/2}A_0'\sqrt{2/(\pi z_i)}$, so that $A_0'\propto e^{(3-p)x_i/2}=2q/[(3-p)z_i]\propto q$. This contrasts with the radial case, in which the amplitude constant is independent of $q$, because $\rho\sqrt\omega$ carries one more power of the exit scale. At late times $z\to0$ and $H_{\nu_p}\to z^{-\nu_p}$, so that $|p_\theta|\propto A_0'e^{-\mathcal Ax/2}z^{-\nu_p}\propto q^{1-\nu_p}$, where $e^{-\mathcal Ax/2}z^{-\nu_p}=q^{-\nu_p}e^{(|\mathcal A|-\mathcal A)x/2}$ is constant for $\mathcal A>0$ and grows as $\rho^{p+1/2}$ for $\mathcal A<0$. Hence $\mathcal P_{\zeta_\rho}\propto k^3|p_\theta|^2\propto k^{5-2\nu_p}$ and
\begin{equation}
n_s-1=5-2\nu_p=\begin{cases}\dfrac{7(2-p)}{3-p}, & p>-\tfrac12,\\[2ex]\dfrac{16-3p}{3-p}, & p<-\tfrac12,\end{cases}
\label{eq:nsz}
\end{equation}
since $5-(2p+1)/(3-p)=7(2-p)/(3-p)$ and $5+(2p+1)/(3-p)=(16-3p)/(3-p)$. For $p>-1/2$ the charge perturbation keeps growing after exit, because the phase gradient drives a charge current whose effect accumulates with the stiffness $\rho^2$ of the Goldstone mode, whereas for $p<-1/2$ it freezes. The constant coefficient gives $14/3$, relational general relativity gives $-14$, and scale invariance occurs at $p=2$. The measured tilt requires $p=2.005\pm0.0006$. Numerical integration of Eq.~\eqref{eq:gold} reproduces Eq.~\eqref{eq:nsz}, with $-14.000$ at $p=8/3$, $0.000$ at $p=2$ and $3.500$ at $p=1$, and with corrections of relative order $z_f^{2\nu_p}$ at the final value $z_f$ that are visible for small $\nu_p$ ($4.63$ against $4.67$ at $p=0$). For an arbitrary smooth $c^2(\rho)$ the results hold locally. If the logarithmic slope $p_{\rm ex}$ varies slowly across the exit of a mode, the Bessel solution applies near $z\sim1$ and the tilt at that scale is given by Eq.~\eqref{eq:ns} or Eq.~\eqref{eq:nsz} with $p=p_{\rm ex}(k)$. The dependence of both indices on $p$ is shown in Fig.~\ref{fig:ns}.

The bounce enters the scenario only through the state of the modes that are inside the sound horizon when the plateau begins, and its effect was tested with the full two-field system for $(n,n')=(5,6)$, $\lambda=-3$, $m=Q=1$, $N=24$, $\kappa=1$ and $p=8/3$, with six wavenumbers $12\le k\le55$ that exit at $\ln\rho_{\rm ex}=6\ln k=14.9$ to $24.0$. The adiabatic vacuum was imposed at the bounce, in the plateau at $\ln\rho=2$, and on the contracting branch at $\ln\rho=2$ and then evolved across the bounce. For $\Rc$ the spectral slopes at the end of the plateau are $-36.022$, $-35.987$ and $-35.983$ against the analytic value $-36$, and the amplitudes differ by at most $8\%$ without a trend in $k$. For $\zeta_\rho$ the slope is $-13.956$ against $-14$. For the constant coefficient $p=0$ the same system with $N=6$ and five wavenumbers $60\le k\le460$ gives $-1.330$ for $\Rc$ against $-1.333$ and $4.619$ for $\zeta_\rho$ against $4.667$, where the residual differences are of the size of the corrections from the finite plateau. The tilt is therefore determined by the dynamics at horizon exit, and the bounce affects no spectral index. Observable modes lie far above the Planck scale at the bounce for realistic $N$, in the regime where deviations from general relativity are expected \cite{JMP}, but they exit at $H^2\propto\rho^{-1}\ll1$ in Planck units, so that as long as the evolution before exit is adiabatic the state at exit is the adiabatic vacuum whatever the dispersion in the earlier regime. All integrations of the mode equations use an eighth order Runge-Kutta method (DOP853) with relative tolerances between $10^{-10}$ and $10^{-13}$. The plateau blow-up occurs at finite $\phi$ and double precision cannot resolve $\phi$ near it, so the full two-field system is integrated in $\phi$ from the bounce to $\ln\rho=2$ and then in $x=\ln\rho$, and the passage across the bounce from the contraction uses the regularised time $\dd\phi=\rho^{-3/2}\dd\tau$. Table~\ref{tab:plat} compares the spectral slopes of $\Rc$ from the numerical plateau integration with Eq.~\eqref{eq:ns}. The free-case closed forms of Eq.~\eqref{eq:modesfree} were verified symbolically.

\begin{table}[htbp]
\caption{Spectral slopes of $\Rc$ from numerical integration of Eq.~\eqref{eq:plateau} and from Eq.~\eqref{eq:ns}.}
\label{tab:plat}
\centering
\begin{tabular}{lccc}
\toprule
$p$ & $\nu$ & numerical & Eq.~\eqref{eq:ns}\\
\midrule
$-4/3$ & 1.5000 & 0.0000 & 0.0000\\
$0$ & 2.1667 & $-1.3333$ & $-1.3333$\\
$1$ & 3.2500 & $-3.5000$ & $-3.5000$\\
$2$ & 6.5000 & $-10.0000$ & $-10.0000$\\
$8/3$ & 19.5000 & $-36.0000$ & $-36.0000$\\
\bottomrule
\end{tabular}
\end{table}

The adiabatic vacuum is an assumption, and a physically motivated alternative is the flat spectrum that Ref.~\cite{GO18} finds for the local volume and the momentum density in a homogeneous coherent state, in which $\langle|\drho_k|^2\rangle$ and $\langle|p_{\theta,k}|^2\rangle$ are independent of $k$ at the initial time. Relative to the vacuum, which has $|\drho_k|^2\propto\omega^{-1}$ and $|p_{\theta,k}|^2\propto\omega$ with $\omega\propto k$, this multiplies the radial amplitude squared by a factor proportional to $k$ and the phase amplitude squared by a factor proportional to $1/k$ if the two sectors were independent. The full two-field system with such an initial state at the bounce gives, for $p=8/3$, the slope $-35.007$ for $\Rc$, which is the vacuum value $-36$ shifted by $+1$, and $-12.961$ for $\zeta_\rho$, shifted by $+1$ with respect to the vacuum value $-14$. The shift for $\zeta_\rho$ has the sign opposite to the naive one, because with the flat state the radial excitation, enhanced by a factor $\sqrt{2\omega}$ relative to the vacuum, feeds the charge perturbation through the term proportional to $Q$ in Eqs.~\eqref{eq:modes} and dominates it. A power-law initial spectrum therefore shifts the indices by order one. This does not alter the conclusions. The shifted indices $-35$ and $-13$ for relational general relativity, and $-1/3$ and $17/3$ for the constant coefficient if the same shifts apply, are all far from the measured value, and no simple initial state of this type brings either variable to $-0.035$ without further tuning.

The resulting indices are collected in Table~\ref{tab:ns}. For the constant coefficient of single-sector GFT the indices $-4/3$ and $14/3$ differ from the measured $-0.035$ by many standard deviations. For relational general relativity the indices $-36$ and $-14$ do so by orders of magnitude, and over the roughly seven e-folds in $\ln k$ of the observed range they give ratios of power of $e^{252}\simeq10^{109}$ and $e^{98}\simeq10^{43}$ between the largest and smallest scales. The amplitude is proportional to $1/\mathcal N$ and is not predicted, but no normalisation helps, since fixing $\mathcal P=2\times10^{-9}$ at one end of the range makes the other end either far larger than unity or unobservably small. The value of $p$ that would give the measured tilt is neither $0$ nor $8/3$ in either sector. It would have to be held to within $0.006$ for the variable $\Rc$ and $0.0006$ for $\zeta_\rho$ over the whole part of the plateau on which the observed wavenumbers leave the sound horizon, which for a gradient exponent near $8/3$ spans about $28$ e-folds. The end of acceleration is also followed by the recollapse after $0.92$ e-folds, so the model has no radiation era to which the exit of a pivot mode could be matched.

\begin{table}[htbp]
\caption{Spectral indices $n_s-1$ of the post-bounce epoch for the two gradient coefficients considered, with the adiabatic vacuum, and the exponents that would reproduce the measured tilt.}
\label{tab:ns}
\centering
\begin{tabular}{lcc}
\toprule
 & $\Rc$ & $\zeta_\rho$\\
\midrule
Constant coefficient, $p=0$ & $-4/3$ & $14/3$\\
Relational GR, $p=8/3$ & $-36$ & $-14$\\
Exponent for $n_s-1=-0.035$ & $-1.283$ & $2.005$\\
\bottomrule
\end{tabular}
\end{table}

\subsection{Other interaction powers}
\label{sec:generaln}

It is natural to ask whether the steep spectra are peculiar to the quintic interaction. Let the potential on a plateau be $U=\lambda\rho^n/n$ with $\lambda<0$ and $E-U>0$, and let $c^2=\kappa^2\rho^p$ with $n>2+p$. Then $\eps=3(6-n)/4$, so that the expansion accelerates for $n>14/3$, the expansion rate in relational time grows as $g\propto\rho^{(n-2)/2}$, and the radial mass squared is $-\tfrac12n(n-1)g^2$. In the variable $x=\ln\rho$ the radial equation becomes
\begin{equation}
y_{xx}+\frac{n-2}{2}\,y_x-\frac{n(n-1)}{2}\,y+q^2e^{-(n-2-p)x}\,y=0 ,
\end{equation}
where $q\propto k$. The substitution $y=e^{-(n-2)x/4}f$ reduces it to Bessel's equation of order $(3n-2)/[2(n-2-p)]$, and the adiabatic vacuum then gives
\begin{equation}
n_s-1=3-\frac{3n-2}{n-2-p}\qquad(\Rc).
\label{eq:generaln}
\end{equation}
For $n=5$ this is Eq.~\eqref{eq:ns}. Three consequences follow. Scale invariance requires $p=-4/3$ for every value of $n$. For every $p\geq0$ one has $n_s-1\leq-4/(n-2)$, so that a constant or growing gradient coefficient always gives a red tilt, which equals $-4/3$ at $n=5$ and $-1$ at $n=6$ when $p=0$. Even the de Sitter plateau of a sextic interaction, with $\eps=0$, therefore does not produce a nearly scale invariant spectrum, because the effective coupling and with it the adiabatic mode continue to grow. Finally, the measured tilt requires $p=n-2-(3n-2)/3.035$, which is negative, between $-1.29$ and $-1.27$, for $n=5$ and $n=6$. For the clock-density variable with $p=0$ and $14/3<n<6$ the corresponding result is $n_s-1=5-(6-n)/(n-2)$, which is strongly blue. Numerical integration reproduces Eq.~\eqref{eq:generaln} with $-1.3332$, $-1.1427$ and $-1.0000$ for $n=5$, $5.5$ and $6$ at $p=0$. In the contraction the condition for modes to leave the sound horizon becomes $p>n-2$.

\section{Confrontation with observations}
\label{sec:obs}

\subsection{Basis of the comparison}

The plateau yields the spectra of the curvature perturbation at the end of the accelerating phase. To compare them with data one has to assume that a later, unmodelled stage converts them into the initial conditions of a standard radiation and matter history without changing their dependence on $k$ on super-horizon scales. This assumption is favourable to the model, since any further scale dependence introduced by the completion would have to be tuned to cancel the one found here. The amplitude is not predicted, and each spectrum is normalised to the observed value $\mathcal P=2.1\times10^{-9}$ at the pivot $k_*=0.05\,{\rm Mpc}^{-1}$ \cite{Planck}.

The primary constraint is the tilt. The Planck analysis gives $n_s=0.9649\pm0.0042$ for a power law spectrum \cite{Planck,PlanckX}, and combinations that include ground based data and baryon acoustic oscillations prefer values up to about $0.974$ \cite{ACT}. None of this affects the comparison, because the predicted tilts differ from any of these values by more than unity. In units of the Planck uncertainty the formal discrepancies are about $310$ and $1100$ standard deviations for $\Rc$ and $\zeta_\rho$ with $p=0$, and about $8600$ and $3300$ standard deviations with $p=8/3$. These numbers are not to be read as Gaussian probabilities, since the measured likelihood is not valid so far from its maximum, and the following tests are therefore stated directly in terms of observable quantities.

The spectra are obtained from the complete mode equations at each wavenumber, which hold both inside and outside the sound horizon. The truncation at second order in spatial derivatives in Eq.~\eqref{eq:S} requires wavelengths long compared with the microscopic scale of the reference cells, not compared with the horizon, and it is well satisfied for the observable modes. Galaxy scales are therefore covered by the primordial calculation, while their later nonlinear evolution is not. Because the asymptotic spectra are exact power laws they have no running of the tilt, in agreement with the measured value $-0.0045\pm0.0067$ \cite{PlanckX}. The difficulty lies entirely in the tilt itself.

\subsection{Large angular scales}

For angular multipoles $\ell\lesssim30$ the temperature anisotropy is dominated by the Sachs-Wolfe effect, and for $\mathcal P\propto k^{n_s-1}$ the band power $D_\ell\propto\ell(\ell+1)C_\ell$ is proportional to
\begin{equation}
\ell(\ell+1)\,\frac{\Gamma\!\big(\ell+\tfrac{n_s-1}{2}\big)}{\Gamma\!\big(\ell+2-\tfrac{n_s-1}{2}\big)} .
\end{equation}
The observed tilt gives $D_2/D_{30}\simeq1.1$ from this term, in line with the nearly flat plateau of the measured spectrum, whose quadrupole is if anything low. The constant coefficient gives $D_2/D_{30}\simeq35$. For $p=8/3$ the integral over wavenumbers diverges at small $k$, and the anisotropy is controlled by the largest modes that the model contains, however small the scale on which it is observed.

\subsection{Galaxy scales and halo abundance}

The abundance of dark matter haloes probes the spectrum independently of the angular anisotropy. Table~\ref{tab:power} gives the ratio of the predicted to the observed primordial power at three wavenumbers. The radius $8\,h^{-1}{\rm Mpc}$, identified with $k=1/R=0.084\,{\rm Mpc}^{-1}$, lies only half an e-fold in $k$ above the pivot, so that the discrepancy there is moderate for the flattest case. It grows rapidly toward galaxy scales.

\begin{table}[htbp]
\caption{Base ten logarithm of the ratio of predicted to observed primordial power, for spectra normalised at $k_*=0.05\,{\rm Mpc}^{-1}$.}
\label{tab:power}
\centering
\begin{tabular}{lccc}
\toprule
 & $k=0.084\,{\rm Mpc}^{-1}$ & $k=1\,{\rm Mpc}^{-1}$ & $k=10\,{\rm Mpc}^{-1}$\\
 & $(8\,h^{-1}{\rm Mpc})$ & (galaxy haloes) & (dwarf haloes)\\
\midrule
$\Rc$, $p=0$ & $-0.29$ & $-1.7$ & $-3.0$\\
$\zeta_\rho$, $p=0$ & $+1.1$ & $+6.1$ & $+10.8$\\
$\Rc$, $p=8/3$ & $-8.1$ & $-46.8$ & $-82.8$\\
$\zeta_\rho$, $p=8/3$ & $-3.2$ & $-18.2$ & $-32.1$\\
\bottomrule
\end{tabular}
\end{table}

\begin{figure}[htbp]
\centering
\includegraphics[width=\textwidth]{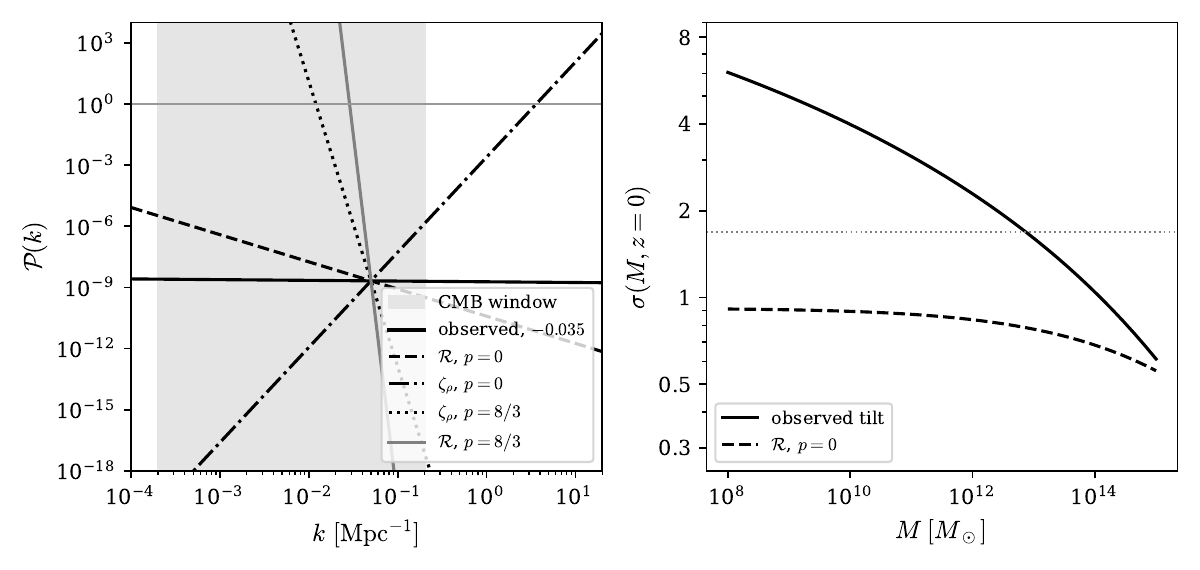}
\caption{Left: primordial spectra of the model, normalised at $k_*=0.05\,{\rm Mpc}^{-1}$, compared with the observed power law. The shaded band is the range of wavenumbers probed by the cosmic microwave background and the horizontal line marks $\mathcal P=1$. Right: root mean square density contrast today as a function of mass for the observed tilt and for $\Rc$ with a constant gradient coefficient. The dotted line is the collapse threshold $\delta_c=1.686$.}
\label{fig:obs}
\end{figure}

The spectrum closest to observation is that of $\Rc$ with a constant coefficient, and it is the only one for which the linear variance of the density field is finite without cutoffs. We have computed it with the transfer function of Ref.~\cite{EH98}, the Planck background parameters \cite{Planck} and the standard growth factor. For the observed tilt this procedure gives $\sigma_8=0.83$, close to the measured $0.81$, and for $n_s-1=-4/3$ it gives $\sigma_8=0.63$. The corresponding variances $\sigma(M)$ on halo mass scales are listed in Table~\ref{tab:halo} and shown in Fig.~\ref{fig:obs}, together with the collapsed mass fraction of the Press-Schechter estimate, $F={\rm erfc}[\delta_c/\sqrt2\,\sigma(M)]$ with $\delta_c=1.686$ \cite{PS}. At a mass of $10^{12}M_\odot$ the variance is lower by a factor of about $2.7$ and the collapsed fraction by a factor of ten. At $10^8M_\odot$ the variance is lower by a factor of about $6.6$ and the collapsed fraction today falls from $0.78$ to $0.06$. Galaxy haloes would be rare and would assemble very late, and the early population of small haloes from which galaxies are built would be largely missing.

\begin{table}[htbp]
\caption{Linear root mean square density contrast today and collapsed mass fraction above mass $M$, for the observed tilt and for $\Rc$ with a constant gradient coefficient.}
\label{tab:halo}
\centering
\begin{tabular}{lcccc}
\toprule
 & \multicolumn{2}{c}{$\sigma(M,z=0)$} & \multicolumn{2}{c}{$F(>M)$}\\
$M/M_\odot$ & observed tilt & $p=0$ & observed tilt & $p=0$\\
\midrule
$10^{8}$ & 6.04 & 0.91 & 0.78 & 0.064\\
$10^{10}$ & 3.99 & 0.89 & 0.67 & 0.059\\
$10^{12}$ & 2.29 & 0.84 & 0.46 & 0.044\\
$10^{14}$ & 1.04 & 0.68 & 0.11 & 0.014\\
\bottomrule
\end{tabular}
\end{table}

The remaining cases fail more severely. For $\zeta_\rho$ with $p=0$ the power reaches unity at $k\simeq3.6\,{\rm Mpc}^{-1}$, so that order unity perturbations would enter the horizon in the radiation era on the scales of galaxies, leading to widespread collapse into black holes instead of the observed structures. For $p=8/3$ the power exceeds unity for $k<0.029\,{\rm Mpc}^{-1}$ for $\Rc$ and $k<0.012\,{\rm Mpc}^{-1}$ for $\zeta_\rho$, so that no nearly homogeneous universe exists on those scales, while on galaxy scales the primordial power is negligible. Normalising instead at galaxy scales does not help, since it transfers the discrepancy to the scales of the microwave background: for $\Rc$ with $p=0$ the pivot power would then be about fifty times too large.

Table~\ref{tab:galnorm} makes the dependence on the choice of normalisation explicit. If a spectrum is instead fixed to the value of the observed power law at $k=1\,{\rm Mpc}^{-1}$, the discrepancy reappears on the scales of the microwave background with the opposite sense.

\begin{table}[htbp]
\caption{Base ten logarithm of the ratio of predicted to observed primordial power for spectra normalised at $k=1\,{\rm Mpc}^{-1}$.}
\label{tab:galnorm}
\centering
\begin{tabular}{lcc}
\toprule
 & $k=0.05\,{\rm Mpc}^{-1}$ (pivot) & $k=2.2\times10^{-4}\,{\rm Mpc}^{-1}$ (horizon)\\
\midrule
$\Rc$, $p=0$ & $+1.7$ & $+4.7$\\
$\zeta_\rho$, $p=0$ & $-6.1$ & $-17.2$\\
$\Rc$, $p=8/3$ & $+46.8$ & $+131.5$\\
$\zeta_\rho$, $p=8/3$ & $+18.2$ & $+51.1$\\
\bottomrule
\end{tabular}
\end{table}

A test that does not use the amplitude of the microwave background at all is obtained for $\Rc$ with $p=0$ by fixing both this spectrum and the observed power law to $\sigma_8=0.81$, the value indicated by the abundance of clusters and by weak lensing. The variance at $10^{8}$, $10^{10}$, $10^{12}$ and $10^{14}M_\odot$ is then $1.17$, $1.15$, $1.07$ and $0.88$, against $5.86$, $3.87$, $2.22$ and $1.01$ for the observed tilt, and the collapsed fraction above $10^{8}M_\odot$ is $0.15$ instead of $0.77$. The shape of the spectrum is therefore excluded by structure on small and intermediate scales independently of its amplitude at large angles.

The same conclusion can be expressed through number densities and epochs of formation, using the normalisation at the microwave background pivot. The Press-Schechter comoving number density of haloes above $10^{12}M_\odot$ falls from $2.8\times10^{-3}$ to $2.4\times10^{-4}\,{\rm Mpc}^{-3}$, and above $10^{8}M_\odot$ from $7.7$ to $0.28\,{\rm Mpc}^{-3}$. At redshift six a halo of $10^{11}M_\odot$ is a three standard deviation peak for the observed tilt and a peak of more than ten standard deviations for the model, whose collapsed fraction is then of order $10^{-26}$. The galaxies that are observed at this and higher redshifts would have no haloes to form in.

A comparison with the rotation curves of galaxies requires a chain of steps: a primordial spectrum, its transfer through a hot phase, linear growth, gravitational collapse and finally the internal structure of the collapsed object. The present analysis supplies the first step and, with the stated assumption on the second and standard gravity for the third, an estimate of the number of haloes. It supplies nothing on the last step. To show that a GFT condensate accounts for rotation curves one would have to derive inhomogeneous bound configurations in the nonlinear regime with the observed density profiles, which requires a treatment of the microscopic theory beyond the long wavelength expansion used here.

These statements concern linear perturbations and the number of haloes. They do not address the internal density profiles of haloes or the rotation curves of galaxies, which depend on nonlinear gravitational evolution and on the nature of the dark matter. The minimal model supplies neither, and whether a GFT condensate can account for rotation curves remains an open problem that the present analysis does not decide.

\subsection{Non-Gaussianity and tensor modes}

The local nonlinearity parameter of the adiabatic mode, $f_{\rm NL}=5/4$ from Eq.~\eqref{eq:nl}, is compatible with the Planck bound $f_{\rm NL}^{\rm local}=-0.9\pm5.1$ \cite{PlanckIX}. Non-Gaussianity therefore provides no independent argument against the model. The tensor-to-scalar ratio is bounded by $r<0.036$ \cite{BK}, but the condensate model contains no derived tensor sector, and no prediction for $r$ is made or used.

\subsection{Summary of signatures and tests}

The primordial signatures of the minimal model are a steep tilt, two curvature perturbations with unequal spectra, which signals a non-adiabatic pressure that a completion would have to process, and local non-Gaussianity of the adiabatic mode. No late time signature is predicted, since the model has no late epoch. Table~\ref{tab:score} collects the confrontation for the most favourable case, $\Rc$ with a constant gradient coefficient.

\begin{table}[htbp]
\caption{Predictions for $\Rc$ with $p=0$ compared with observation or with the same calculation for the observed tilt.}
\label{tab:score}
\centering
\small
\begin{tabular}{lccc}
\toprule
Quantity & Reference value & Model & Verdict\\
\midrule
$n_s-1$ & $-0.035\pm0.004$ \cite{Planck} & $-1.33$ & excluded\\
Running of the tilt & $-0.0045\pm0.0067$ \cite{PlanckX} & $0$ & compatible\\
$D_2/D_{30}$, Sachs-Wolfe term & $1.1$ & $35$ & excluded\\
$\sigma_8$, pivot normalisation & $0.81$ & $0.63$ & in tension\\
$F(>10^{8}M_\odot)$, fixed $\sigma_8$ & $0.77$ & $0.15$ & in tension\\
$F(>10^{11}M_\odot)$ at $z=6$ & $3\times10^{-3}$ & $2\times10^{-26}$ & excluded\\
$f_{\rm NL}^{\rm local}$ & $-0.9\pm5.1$ \cite{PlanckIX} & $1.25$ & compatible\\
$r$ & $<0.036$ \cite{BK} & not derived & no test\\
\bottomrule
\end{tabular}
\end{table}

\section{The contraction and the cyclic repetition}
\label{sec:cyc}

When perturbations are to be generated in the contraction, the passage through the bounce is a transfer problem. The homogeneous equations are invariant under $\phi\to2\Phi-\phi$, so the contracting branch is the time reverse of the expanding one, with $\eps=\tfrac34$ and $g<0$ on the plateau, and Eqs.~\eqref{eq:plateau} and \eqref{eq:gold} hold in the decreasing variable $x$. A mode leaves the sound horizon during the contraction if and only if $ck/|g|\propto\kappa k\,\rho^{(p-3)/2}$ decreases as $\rho$ decreases, which requires $p>3$, in either sector. For $p<3$, including $p=0$ and $p=8/3$, the ratio increases and modes only enter the sound horizon. The kinematic statement $\dd\ln|aH|=(1-\eps)\dd\ln a$ with $\eps=\tfrac34<1$ says the same, namely that the comoving Hubble radius grows in contraction. This is why contracting scenarios that do generate spectra rely on a stiffer effective equation of state, with $\eps>1$, or on a second field \cite{Lehners}, neither of which the minimal condensate supplies. Modes with $\kappa k<1$ remain outside the sound horizon on both branches and at the bounce, so that no sub-horizon vacuum exists in which to define their state. Modes with $\kappa k>1$ exit in the expansion at $\rho_{\rm ex}\propto(\kappa k)^{2/(3-p)}$, are inside the sound horizon in the contraction below that radius and at the bounce, and cannot cross it outside the horizon. No range of wavenumbers is both generated in the contraction and super-horizon at the bounce. A coefficient with $p>3$ would allow generation, with growing radial mode $\drho\propto\rho^{-4}$, Bessel order $13/[2(p-3)]$, $n_s-1=3-13/(p-3)$ and scale invariance at $p=22/3$. It would, however, imply a proper sound speed squared $\propto\rho^{p-8/3}$ that grows with the volume, which contradicts both the single-sector kernel and the free limit. If an extension generates a spectrum in the contraction by other means, its transfer through the bounce is given by Eq.~\eqref{eq:modesfree} in the free case and by the regular system of Eqs.~\eqref{eq:modes} in the interacting case.

In a cyclic universe the perturbations of the expansion must also be followed through the turnaround and the contraction into the next bounce. For $\rho\gg1$ the orbit near the turnaround is scale free. With $s=\rho/\rho_t$ and $T=\phi\sqrt{2|\lambda|/5}\,\rho_t^{3/2}$ one has $(\dd s/\dd T)^2=s^5(1-s)$, and the radial fluctuation obeys $y_{TT}=-\Omega^2y$ with
\begin{equation}
\Omega^2=\tilde K^2s^{p}-10s^3+15s^4,\qquad\tilde K^2=\frac{5\kappa^2k^2}{2|\lambda|}\rho_t^{p-3} .
\label{eq:omega}
\end{equation}
The reduction is needed numerically, because at the turnaround the conserved energy is smaller than the rounding error of the potential in double precision for realistic $N$, so that the unscaled orbit cannot be integrated across the cycle. In the scaled variables $E=Q=m=0$ is exact, and the single parameter $\tilde K$ is related to the exit radius by $s_{\rm ex}=[(3-p)\tilde K/2]^{2/(3-p)}$. The turnaround is integrated with the algebraic form of the background on the expanding and contracting legs, which removes energy drift, and with the second-order equation of the background through the turning point.

The transfer through the turnaround can be obtained in closed form. Write $y_{TT}=(10s^3-15s^4)y-\tilde K^2s^py$ and let $y_1=s_T=\pm s^{5/2}\sqrt{1-s}$ be the odd solution at $\tilde K=0$. The second solution is $y_2=y_1\int\dd T/y_1^2$. With $u=\sqrt{1-s}$, which changes sign through the turnaround, $\dd T/y_1^2=-2s^{-15/2}u^{-2}\dd u$ and the integral equals $2/u-15u+\dots$, so that $y_2=s^{5/2}u\,(2/u-15u+\dots)=s^{5/2}(2-15u^2+\dots)$ is even in $u$ and regular. At small $s$ it behaves as $-\tfrac{2}{13}s^{-4}+c_0s^{5/2}$, and the Wronskian is $y_1y_2'-y_1'y_2=1$. The even solution takes the same values on the two legs, while $y_1$ changes sign and contains only the powers $s^{5/2+j}$. A mode that has grown as $s^{5/2}$ in the expansion therefore continues as $s^{5/2}$ in the contraction, where it decays, and nothing is transferred into $s^{-4}$, the mode that grows in the contraction. The even solution is, up to a multiple of $y_1$, the derivative of the orbit with respect to the GFT energy.

A nonzero wavenumber breaks this symmetry at order $\tilde K^2$, because the gradient term shifts the local energy of a patch in proportion to $\tilde K^2$ times the amplitude of the growing mode, and the shifted energy excites $y_2$. To first order in $\tilde K^2$ write $y=\alpha y_1+\beta y_2$ with slowly varying coefficients. Differentiating the Wronskian of $y_1$ and $y$ gives $\dd\beta/\dd T=-\tilde K^2s^py_1y$, and inserting $y\simeq A_+y_1$, where $A_+$ is the amplitude of $s^{5/2}$ left by the expansion, and integrating over both legs with $\dd T=\dd s/(\pm s^{5/2}\sqrt{1-s})$ and $y_1^2=s^5(1-s)$, one finds
\begin{align}
\Delta\beta&=-2\tilde K^2A_+\int_0^1s^{p+5/2}(1-s)^{1/2}\dd s\nonumber\\
&=-2\tilde K^2A_+\Beta\!\left(p+\tfrac72,\tfrac32\right),
\end{align}
with $\Beta$ the Beta function. The coefficient of $s^{-4}$ in the contraction is $B_-=\tfrac{2}{13}|\Delta\beta|=\tfrac4{13}\Beta\,\tilde K^2A_+$. The volume perturbation $\Rc\propto y/s$ is amplified, relative to its value at the end of acceleration, $s=1/4$, where $y_1(s_{\rm end})/s_{\rm end}=0.1083$, by
\begin{equation}
G(s)=\frac{|\Rc(s)|}{|\Rc(s_{\rm end})|}=\frac{4\Beta(p+\frac72,\frac32)}{13\times0.1083}\,\tilde K^{2}s^{-5},
\label{eq:G}
\end{equation}
for $s_{\rm re}<s\ll1$, where $s_{\rm re}=s_{\rm ex}$ is the radius of re-entry into the sound horizon, at which $z=\tfrac{2\tilde K}{3-p}s^{-(3-p)/2}=1$. At re-entry $\tilde K^2=\tfrac{(3-p)^2}{4}s_{\rm re}^{3-p}$ and $s_{\rm re}=\rho_{\rm ex}/\rho_t=e^{-3\Delta N/2}$, so that
\begin{equation}
G_{\rm re}=c_G(p)\,e^{\frac32(2+p)\Delta N},\qquad c_G(p)=\frac{4\Beta}{13\times0.1083}\frac{(3-p)^2}{4},
\label{eq:Gre}
\end{equation}
where $\Delta N=\tfrac23\ln(\rho_t/\rho_{\rm ex})$ is the number of e-folds between horizon exit and the turnaround, $c_G(8/3)=4.3\times10^{-3}$ and $c_G(0)=0.78$. Each e-fold between exit and the turnaround raises the amplitude by $e^7$ for relational general relativity and by $e^3$ for the constant coefficient.

\begin{figure}[htbp]
\centering
\includegraphics[width=\textwidth]{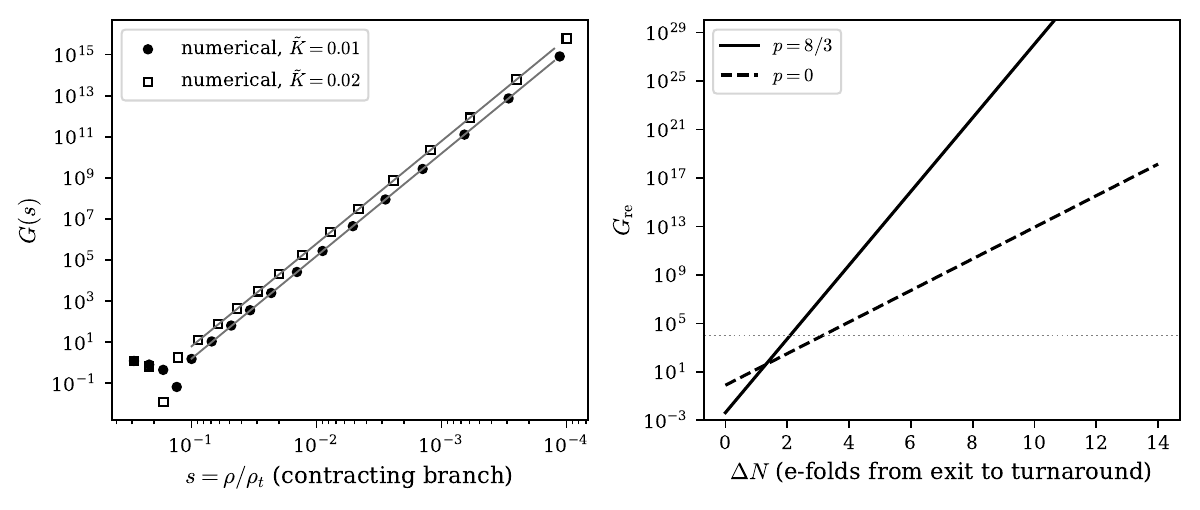}
\caption{Left: amplification $G$ of the volume perturbation along the contraction for $p=8/3$ and $\tilde K=0.01$ and $0.02$, from the numerical integration (points) and Eq.~\eqref{eq:G} (lines). Right: amplification at re-entry into the sound horizon as a function of the number of e-folds between exit and the turnaround, from Eq.~\eqref{eq:Gre} for $p=8/3$ and $p=0$. The dotted line marks $G=10^4$.}
\label{fig:G}
\end{figure}

The same calculation gives the occupation number of the radial mode relative to the adiabatic vacuum of the starting epoch. The amplitude $A_+$ follows from the Hankel solution of Sec.~5 with $a_\lambda=1$ and $q=\tilde K$, namely $|A_+|=\sqrt{\pi/[2(3-p)]}\,\Gamma(\nu)\pi^{-1}((3-p)/\tilde K)^{\nu}$. The contracting leg continues $s^{-4}\propto e^{-3x/4}z^{\nu}$ into $e^{-3x/4}J_\nu(z)$, whose amplitude at large $z$ is $\sqrt{2/\pi z}$ times $C=B_-\Gamma(\nu+1)((3-p)/\tilde K)^{\nu}$, and the occupation number $|\beta|^2=\Omega|y|^2/2$ evaluates to $(3-p)C^2/(2\pi)$ independently of the endpoint, so that
\begin{align}
|\beta|^2=&\frac{4\Beta(p+\tfrac72,\tfrac32)^2}{169\pi^2}\,\Gamma(\nu)^2\Gamma(\nu+1)^2\nonumber\\
&\times\tilde K^{4}\Big(\frac{3-p}{\tilde K}\Big)^{4\nu},
\label{eq:beta}
\end{align}
which scales as $\tilde K^{4-4\nu}$, that is $\tilde K^{-74}$ for $p=8/3$ and $\tilde K^{-14/3}$ for $p=0$. This number depends on the normalisation of the vacuum and measures the excitation of the state, whereas Eq.~\eqref{eq:G} does not.

The closed forms were validated against numerical integration of the complete cycle. For $p=8/3$ the ratio of the numerical to the closed-form $|\beta|^2$ is $1.000$ to $1.005$ for $\tilde K\le0.4$ (Table~\ref{tab:beta}), and the numerical local slope is $-74.00$ in three intervals between $\tilde K=0.003$ and $0.024$. Equation~\eqref{eq:G} is reproduced to $2.5\%$ at $s=0.02$ and to $1\%$ or better for $10^{-5}\le s\le10^{-3}$, as shown in Fig.~\ref{fig:G}. For $p=0$ the ratio tends to $1$ as $\tilde K\to0$ ($0.913$, $0.945$, $0.971$, $0.982$ and $0.989$ at $\tilde K=0.01$, $0.005$, $0.002$, $0.001$ and $0.0005$), with corrections that are larger because the Bessel order $\nu=13/6$ is small. The results are converged. Changing the relative tolerance from $10^{-9}$ to $10^{-13}$ alters $|\beta|^2$ by at most $7\times10^{-9}$, moving the matching point on the turnaround from $s=0.3$ to $0.7$ changes it by at most $6\times10^{-12}$, and changing the sub-horizon margin of the starting point by a factor of ten changes it by at most $1.1\times10^{-3}$. Unitarity, $|\alpha|^2-|\beta|^2=1$, holds to double precision wherever it can be resolved.

\begin{table}[htbp]
\caption{Bogoliubov coefficient $|\beta|^2$ after one passage through the turnaround for $p=8/3$: numerical integration and Eq.~\eqref{eq:beta}.}
\label{tab:beta}
\centering
\begin{tabular}{lccc}
\toprule
$\tilde K$ & numerical & closed form & ratio\\
\midrule
0.03 & $4.83\times10^{138}$ & $4.83\times10^{138}$ & 1.000\\
0.1 & $9.80\times10^{99}$ & $9.79\times10^{99}$ & 1.001\\
0.4 & $2.76\times10^{55}$ & $2.74\times10^{55}$ & 1.005\\
0.8 & $1.30\times10^{33}$ & $1.45\times10^{33}$ & 0.89\\
\bottomrule
\end{tabular}
\end{table}

The amplification has a simple meaning. The returning mode is the derivative of the orbit with respect to the GFT energy, and a relative change of the energy that is small at the turnaround changes the orbit enormously near the bounce, where the volume depends on $E$ and $Q$ and where the mode $\rho^{-4}$ has its largest amplitude. A volume perturbation remains linear at re-entry only if $\Rc(s_{\rm end})<1/G_{\rm re}$, which for $p=8/3$ is $2\times10^{-4}$ for modes that exit two e-folds before the turnaround and $10^{-28}$ for modes that exit ten e-folds before it, and for $p=0$ is $3\times10^{-3}$ and $10^{-13}$. Linear perturbation theory therefore cannot be continued through one cycle for any mode that exits earlier than the last stretch of the plateau, unless the volume perturbation at the end of acceleration is smaller than these values. This statement concerns the inhomogeneous perturbations and does not imply that the homogeneous cyclic orbit is itself unstable, since the coefficient vanishes for $k\to0$. The single-bounce results of Sec.~5 use no state inherited from an earlier cycle and are unaffected. The calculation treats the radial sector, which carries the volume perturbation.

\section{Discussion and conclusions}
\label{sec:disc}

\subsection{An effective tensor sector}

Tensor modes have not been defined in GFT condensate cosmology \cite{GM25,GerOW}, and the isotropic condensate used here does not contain the anisotropic degrees of freedom from which gravitons would have to arise. It is nevertheless instructive to ask what an effective graviton sector would give, with the understanding that nothing in the following is derived from the condensate model and that no conclusion of the paper depends on it. Take the two polarisations $h_+$ and $h_\times$ of a transverse traceless perturbation of the spatial metric of the emergent geometry, $\gamma_{ij}=a^2(\delta_{ij}+h_{ij})$ in rod coordinates, with the action of general relativity and a possibly time-dependent effective Newton constant $G_T$,
\begin{equation}
S_T=\frac{1}{64\pi G_T}\int\dd t\,\dd^3x\,a^3\Big[\dot h_{ij}\dot h_{ij}-\frac{1}{a^2}\partial_kh_{ij}\partial_kh_{ij}\Big].
\end{equation}
With $\dd t=N\dd\phi$ and $N=a^3/\pi_\phi$ one has $a^3/N=\pi_\phi$ and $Na=a^4/\pi_\phi$, so that per polarisation
\begin{align}
S_T&=\frac12\int\dd\phi\,\dd^3\chi\,M_T\Big[h'^2-c_T^2(\nabla h)^2\Big],\nonumber\\
M_T&=\frac{\pi_\phi}{16\pi G_T},\quad c_T^2=\frac{a^4}{\pi_\phi^2}.
\end{align}
For a fixed Newton constant $M_T$ is constant, while for the effective coupling $G_{\rm eff}$ of Sec.~3 one has $M_T\propto\rho^{-3}$ on the plateau. The propagation speed in relational time is $c_T=a^2/\pi_\phi\propto\rho^{4/3}$, which is the light-cone coupling and corresponds to $p=8/3$ irrespective of the gradient exponent of the scalar sector. The equation of motion is $h''+(M_T'/M_T)h'+c_T^2k^2h=0$, and for $M_T\propto\rho^{q_M}$ one has $M_T'/M_T=q_Mg$, so that in the variable $x$
\begin{equation}
h_{xx}+\big(\tfrac32+q_M\big)h_x+q^2e^{-(3-p_T)x}h=0,\qquad p_T=\tfrac83.
\end{equation}
The substitution $h=e^{-(3/2+q_M)x/2}f$ gives Bessel's equation of order $\nu_T=|\tfrac32+q_M|/(3-p_T)$. The vacuum normalisation, obtained by matching $(2M_T\omega)^{-1/2}$ as in Sec.~5, is independent of $q$, and the late-time amplitude is proportional to $q^{-\nu_T}$, so that
\begin{equation}
n_t=3-2\nu_T=3-\frac{|3+2q_M|}{3-p_T}.
\end{equation}
For $q_M=0$ and for $q_M=-3$ this gives $n_t=-6$, in the second case with a growing super-horizon amplitude, and numerical integration confirms both values to four digits. It gives $0$ and $-12$ for $q_M=-1$ and $q_M=1$, which no identification of the Planck mass selects. For comparison, exact power-law inflation with $\eps=3/4$ and a fixed Planck mass gives $n_s-1=n_t=-6$ and $r=16\eps=12$. The tensor index above is a consequence of three assumptions, namely that gravitons exist as transverse traceless perturbations of the emergent geometry, that their action is that of general relativity with the stated prefactor, and that they are in the adiabatic vacuum. It is not a prediction of the GFT condensate model, it is not used in the conclusions, and it does not enter the exclusion of the model, which rests on the scalar sector alone.

\subsection{Conclusions}

The question posed by the geometric inflationary epoch of the interacting GFT condensate is whether quantum geometry, in the form of fluctuations of the condensate, can generate the observed perturbations without an inflaton. The answer obtained here is negative for the minimal model: within the scalar framework, for the stated gradient choices and in the early stage described by a single condensate mode without dark sector perturbations, it cannot be the origin of the observed primordial spectrum. The homogeneous dynamics fixes the plateau uniquely. The interaction power $n=5$ is the only integer that gives acceleration with a slow-roll parameter between zero and one, and it gives exactly $3/4$, together with an effective gravitational coupling that grows as $\rho^3$ and a recollapse that follows the end of acceleration after $0.92$ e-folds for any couplings. The fluctuation theory inherits these properties. The radial fluctuation has a tachyonic mass squared equal to ten times the square of the rate of change of the background, which makes the volume perturbation on uniform clock slices grow after horizon exit in proportion to the Hubble rate in relational time, and the phase fluctuation drives a charge current that makes the clock-density perturbation grow after exit for gradient exponents above $-1/2$. The scaling symmetry of the plateau turns both spectra into exact power laws, whose indices are fixed by the orders of two Hankel functions.

What decides the tilt is the gradient coefficient. The kernel of the GFT action fixes the quadratic action up to this single coefficient, and the indices depend on it only through its logarithmic slope at horizon exit. Single-sector GFT has a constant coefficient, which gives $-4/3$ and $14/3$ for the two curvature perturbations. The coefficient that general relativity requires for wave propagation in relational time scales as $a^4/\pi_\phi^2$, is not available in the single-sector model and has to be supplied by an additional construction, and it gives $-36$ and $-14$. The measured tilt would need the exponents $-1.283$ for the uniform-clock variable or $2.005$ for the uniform clock-density variable, held to within a few thousandths over the plateau, and nothing in the model produces them. The failure is therefore not a question of the interaction couplings, since the exponent of the radial mass is fixed by the powers $n=5$ and $n'=6$ through the scaling of the plateau. A flat initial state in place of the adiabatic vacuum shifts the indices by order one and does not change this. The steepness of the spectra for the general relativistic coefficient also makes the normalisation irrelevant, because the dynamic range of the observed window exceeds $10^{40}$, and the model has no radiation era to which the exit of a pivot mode could be matched. The exclusion for the constant coefficient follows within the scalar framework for single-sector GFT, whereas the exclusion for the relational general relativistic coefficient is conditional on that imported scaling. Both rest on the premises of Sec.~2, and neither relies on any tensor statement.

The boundary of this conclusion is as follows. It applies to the early single mode stage without dark sector perturbations. It does not apply to scenarios of dark energy or dark matter in group field theory, and it says nothing about the formation of the internal structure of haloes or about galaxy rotation curves, which remain open problems for the condensate framework.

\subsection{Domain of validity and relation to the dark sector of group field theory}

It is useful to state what has not been excluded. The exclusion concerns the generation of the primordial spectrum by the early single mode condensate with interaction powers $(n,n')=(5,6)$ and $\mu>0$. It does not apply to GFT scenarios of dark energy or dark matter, and the model analysed here is not intended to explain late time acceleration: it recollapses $0.92$ e-folds after the acceleration ends and has no radiation or matter era.

The parameters used in the dark sector literature are related to ours but are not the same. The phantom like dark energy of Ref.~\cite{OP} requires two condensate modes with sextic interactions, and in the richest case considered there the two modes carry the powers $(5,6)$ with couplings $\mu$ of opposite sign, so that one mode keeps growing at late times instead of recollapsing. The dynamical dark energy of Refs.~\cite{MLO,GrO} is again a late time property of the interacting condensate with an asymptotic de Sitter regime. The model of Ref.~\cite{CGOP}, which yields both a cosmological constant and a dust like term, uses quartic and sextic interactions of a single mode in a quantum treatment with a Gaussian closure, in a regime where those terms remain subdominant to the clock. Its authors note that the clustering of the dust like component has still to be established through its perturbations. Our conclusions should therefore not be transferred to any of these scenarios. Conversely, their background results do not by themselves supply a primordial spectrum.

The separation between the two regimes can be stated in terms of the variables of this paper. The acceleration studied here occurs at $1\ll\rho\ll\rho_{\rm end}$ with $w=-1/2$ and ends at a finite volume, and the model never enters a later stage of low energy density with $w$ close to $-1$, since it turns around at $\rho_t$. A late time dark energy era requires a different potential at large volume. As for its fluctuations, a dynamical equation of state does need perturbations, but in these scenarios it is the collective behaviour of the condensate itself, so that the fluctuations are those of the condensate modes and no further field has to be added. If a later stage of this kind were appended after the plateau, modes that had already left the sound horizon would retain the wavenumber dependence acquired there, provided the later stage introduces no new dependence on $k$.

The dust like component of Ref.~\cite{CGOP} originates from an interaction term of the same mode and not from a separate conserved charge. In the present mean field language a quartic term adds to the potential a contribution suppressed by $1/\rho$ on the plateau. Numerical integration with $U=-\rho^5/5-\kappa_4\rho^4/4$ and $p=0$, in units $|\lambda|=1$, gives the tilt $-1.3333$ for $\kappa_4=1$ and $-1.3339$ for $\kappa_4=3$.

\subsection{Implications for alternative theories of gravity}

Two lessons extend beyond the particular model. First, an accelerating solution obtained from a growing effective gravitational coupling differs physically from one driven by a slowly rolling field even when the two are given similar equations of state. Here the adiabatic mode grows after horizon exit because a local excess of volume carries a stronger coupling, and the power law inflation estimate that uses a fixed coupling gives the wrong tilt. Second, a background that a modified theory of gravity reproduces exactly, as limiting curvature mimetic gravity can for GFT condensates \cite{dCmim}, leaves the spatial gradient sector undetermined, and it is that sector which fixes the spectrum. A proposal of this kind should therefore be judged on its perturbations, with the gradient structure derived and not assumed.

Dark energy that is a collective effect of the low density, late time regime has no independent propagating perturbation on the plateau. If a second condensate mode is present already at early times, its fluctuations are dynamically independent of those of the dominant mode as long as the interactions do not couple different modes, and they reach the observables only through the total volume and the total clock momentum. The analysis of \ref{app:multi} shows that this does not restore a nearly scale invariant spectrum. Interactions that couple modes, and fluctuations beyond the mean field, would enlarge the system of Eqs.~\eqref{eq:modes} to a coupled one and lie outside the present treatment.

\subsection{Further results and outlook}

Independently of the verdict the analysis yields several results of interest. The long wavelength limit has the structure of the separate universe framework with interactions restored, and in the free regime with vanishing GFT energy its charge mode reproduces the separate universe mode of general relativity exactly and satisfies the momentum constraint through the bounce, while the shift of the bounce time does not, which explains why the uniform clock and uniform clock-density curvature perturbations differ. The long wavelength sector is regular at the bounce because the variable $\drho/\rho$ is built from the condensate and not from gauge-dependent quantities divided by the Hubble rate. The nonlinear extension is exact in the gradient expansion and shows that the adiabatic mode of the clock acts as a shift of the local end time of the plateau. A mode can leave the sound horizon in the contraction only for a gradient exponent above $3$, which excludes generation in the contraction for both coefficients. In a cyclic universe the turnaround converts the growing mode of the expansion into the mode that grows in the contraction through a gradient-induced shift of the local GFT energy, and the volume perturbation is amplified by the factor of Eq.~\eqref{eq:Gre}, so that perturbations leave the linear regime within one cycle unless their amplitude at the end of acceleration is below the stated thresholds.

The scope of the result is set by the ingredients of Table~\ref{tab:status}. It applies to the interacting condensate with the volume and clock-momentum identification in which the geometric inflationary epoch is formulated, with the effective relational reconstruction of the metric of Sec.~2, with Gaussian fluctuations about the mean field and with the gradient coefficient of the single-sector kernel or the general relativistic benchmark. Two constructions would test whether the conclusion survives. The first is the effective metric of Ref.~\cite{GM24} applied to the interacting condensate, which defines the scale factor and the clock momentum differently and has not been developed for interactions. The second is a two-sector GFT with entanglement between sectors \cite{JMP}, in which the gradient coefficient is state dependent. The present results state what such an extension must provide to be viable. It needs a plateau in which the gradient coefficient scales with the exponent given above, a recollapse delayed enough to leave room for reheating and a thermal history, and a mechanism that suppresses the transfer of the growing mode into the contraction-growing mode at the turnaround if cyclic repetition is to be retained. Beyond these, a theory of the handover to a hot phase and of nonlinear structure formation would be needed before the condensate could be tested against galaxy data in full.

\section*{Data availability}
No new observational data were generated. The scripts that produce the figures and the numbers of the comparison with observation accompany the source files.

\appendix
\section{Additional condensate sectors}
\label{app:multi}

Consider several isotropic modes $j$ whose interactions do not couple different modes, as in the isotropic restriction used in Ref.~\cite{OP}. The action is a sum of copies of Eq.~\eqref{eq:S}, each with its own couplings and gradient coefficient $c_j^2$, and each mode has a conserved charge $Q_j$. The fluctuations $(\delta\rho_j,\delta\theta_j)$ obey Eqs.~\eqref{eq:modes} with the background of their own mode, so that the system for all modes is block diagonal. The observables are collective,
\begin{equation}
V=\sum_jV_j\rho_j^2,\qquad\pi_\phi=\hbar\sum_jQ_j,
\end{equation}
and the two curvature perturbations become weighted sums,
\begin{align}
\Rc+\tfrac13\nabla^2E&=\tfrac23\sum_jf_j\,\frac{\delta\rho_j}{\rho_j},&f_j&=\frac{V_j\rho_j^2}{V},\nonumber\\
\zeta_\rho&=\sum_jw_j\,\frac{\delta Q_j}{3Q_j},&w_j&=\frac{Q_j}{\sum_kQ_k}.
\end{align}
Let mode $1$ be on its plateau, $\rho_1\propto(\phi_1-\phi)^{-2/3}$. A mode whose interactions would drive it to large values only at a later relational time, or not at all, stays finite up to $\phi_1$. Its volume fraction then falls as $f_j\propto\rho_1^{-2}$, and since $\delta\rho_1/\rho_1$ grows as $\rho_1^{3/2}$ while $\delta\rho_j$ remains bounded on the finite interval, its contribution to $\Rc$ relative to that of mode $1$ falls as $\rho_1^{-7/2}$. The spectral index of $\Rc$ is therefore that of the dominant mode.

If two modes with the same interaction power and gradient exponent are tuned to reach the plateau blow-up at the same relational time \cite{OP}, the fractions $f_j$ tend to constants. Each mode then has the same radial mass in units of its own expansion rate and hence the same spectral index, and the index of the sum is unchanged.

The charge weights $w_j$ are constants and are not diluted by the expansion. A spectator mode with a constant gradient coefficient and fluctuations in the adiabatic vacuum keeps $|\delta Q_j|^2\propto k$, which contributes $\mathcal P\propto k^4$. The dominant mode contributes $k^{14/3}$ for $p=0$ and $k^{-14}$ for $p=8/3$. For any sum of uncorrelated power laws $\mathcal P=\sum_i\mathcal P_i$ with indices $s_i$, the local index is the mean of the $s_i$ with weights $\mathcal P_i/\mathcal P$, and its running ${\rm d}^2\ln\mathcal P/{\rm d}(\ln k)^2$ equals the variance of the $s_i$ with the same weights. For $p=0$ both indices are close to four or larger and the observed value is never reached. For $p=8/3$ the local index does pass through $-0.035$, but there the running is of order $50$, against a measured value consistent with zero at the level of $0.01$ \cite{PlanckX}. Additional decoupled modes of this kind therefore do not provide a nearly scale invariant spectrum over the observed range. A mode engineered to carry such a spectrum would be a new source of perturbations, comparable to a curvaton, and would constitute a different model.
\subsection{Gravitational coupling between sectors}

One may ask whether the modes, even when their interactions are independent, influence each other gravitationally, as species do in general relativity through the metric. In the mean field theory used here the fields $\sigma_j$ are functions of the reference coordinates, their action contains no metric and no constraint, and the lapse does not enter the equations in relational time. A collective quantity can appear only in coefficients such as the gradient coefficient, which for $p=8/3$ depends on the total volume and the total clock momentum. Its fluctuation multiplies spatial gradients of the background, which vanish, and therefore first contributes to the action at third order. At linear order the collective dependence enters only through the homogeneous value of $c_j^2$. A construction in which the fluctuations of different sectors are coupled through metric potentials and constraints would amount to importing the perturbation equations of general relativity, which is a different theory from the one analysed here.

\subsection{Interactions that couple modes}

Suppose now that the potential $W(\rho_1,\dots,\rho_M)$ couples the modes while remaining independent of their phases, so that each $Q_j$ is conserved. With the fields normalised to a common kinetic coefficient, the system of Eqs.~\eqref{eq:modes} for $2M$ variables becomes
\begin{align}
\drho_j'&=p_{\rho j},\qquad\dth_j'=\frac{1}{\rho_j^2}\Big(p_{\theta j}-\frac{2Q_j\drho_j}{\rho_j}\Big),\qquad p_{\theta j}'=-c_j^2k^2\rho_j^2\,\dth_j,\nonumber\\
p_{\rho j}'&=\frac{2Q_j}{\rho_j^3}\Big(p_{\theta j}-\frac{2Q_j\drho_j}{\rho_j}\Big)-\sum_l\Big[\frac{\partial^2W}{\partial\rho_j\partial\rho_l}+\Big(c_j^2k^2-\frac{Q_j^2}{\rho_j^4}\Big)\delta_{jl}\Big]\drho_l .
\end{align}
The mass matrix is no longer diagonal. Consider a cross term proportional to $\rho_1^a\rho_2^b$ added to the quintic plateau of mode $1$, with $p=0$. On the plateau $\rho_1\propto(\phi_1-\phi)^{-2/3}$. For $a<3$ the force that the cross term exerts on mode $2$ is twice integrable up to $\phi_1$, so that $\rho_2$ and $\drho_2$ remain finite. The correction to the radial mass of mode $1$ falls relative to the leading one as $\rho_1^{a-5}$, and the off diagonal source $\propto\rho_1^{a-1}\drho_2$ produces a particular solution for $\drho_1$ that is subleading with respect to the growing mode $\rho_1^{5/2}$. The spectral index of $\Rc$ is then unchanged for modes that leave the sound horizon well inside the plateau. We have integrated the coupled equations for $a=b=2$, with the second mode given the free potential $W_2=-m_2^2\rho_2^2/2$, $m_2^2=0.1$, and both vacua included. For a cross term $\pm0.05\,\rho_1^2\rho_2^2$ the tilt is $-1.3332$, as for the uncoupled pair and for the single mode. Cross terms with $a\geq3$, and interactions that depend on the phases and so violate charge conservation, can change the asymptotic behaviour of both modes and are not covered by this argument.

\end{document}